\pdfoutput=1
\documentclass[reprint,pre,amsmath,amssymb,superscriptaddress,floatfix]{revtex4-2}

\usepackage{graphicx}
\usepackage{bm}
\usepackage{booktabs}
\usepackage{placeins}
\usepackage{hyperref}
\hypersetup{colorlinks=true,linkcolor=blue,citecolor=blue,urlcolor=blue,
  pdfauthor={Americo Cunha Jr},
  pdftitle={Impulse saturation and a restitution law for energy transfer by repeated collisions},
  pdfkeywords={vibro-impact dynamics, non-smooth dynamics, impulse saturation, coefficient of restitution, periodic Green's function, energy harvesting}}

\newcommand{\M}{\mathsf{M}}
\newcommand{\C}{\mathsf{C}}
\newcommand{\K}{\mathsf{K}}
\newcommand{\SM}[1]{SM, Sec.~#1}
\newcommand{\As}{\mathsf{A}}
\newcommand{\I}{\mathsf{I}}
\newcommand{\Ph}{\mathsf{\Phi}}
\newcommand{\Sa}{\mathsf{S}}
\newcommand{\Rr}{\mathsf{R}}
\newcommand{\cpos}{\bm c}
\newcommand{\cvel}{\bm c'}
\newcommand{\code}[1]{\texttt{#1}}

\begin{document}

\title{Impulse saturation and a restitution law for energy transfer\\ by repeated collisions}

\author{Americo Cunha Jr.}
\affiliation{Laborat\'orio Nacional de Computa\c{c}\~ao Cient\'ifica -- LNCC, Petr\'opolis, RJ, Brazil}
\affiliation{Universidade do Estado do Rio de Janeiro -- UERJ, Rio de Janeiro, RJ, Brazil}

\date{\today}

\begin{abstract}
A body driven against a compliant structure transfers momentum and energy in brief, phase-sensitive collisions. For linear bodies with Newtonian impacts, we show that the impulse of the motion with one impact per period is a kinematic envelope times a universal factor of two invariants, the gap ratio $r$ and a detuning $K$ that measures the displacement memory of earlier impacts: the height at which a straight line meets the unit circle. The impulse never exceeds its envelope, and it saturates when the memory of earlier impacts alone closes the gap, the damped counterpart of the backbone of free impacting motion. Passivity makes the impact-damping number that sets the envelope non-negative. Restitution enters through one factor only, and its effect separates exactly into a geometric sensitivity, which depends on $K$, $r$ and the branch and diverges at folds, and a dissipative one, the share of restitution in the total impact damping. Energy obeys different rules. The power that the impulse train delivers to the load is bounded by the energy the receiver absorbs, through a conversion factor between zero and one, and interference with the directly forced motion can make larger impulses deliver less power. In a pendulum-driven piezoelectric harvester, a 7.5-fold increase of the impulse near a fold raises the power 220-fold, and interference contributes a factor of 3.8. Simulations of the full nonlinear model and of 200 random designs show that the impact resonances predicted by the spectrum of the contact are far more common than those realized by stable, admissible motion.
\end{abstract}

\maketitle

Repeated collisions are a common way to move mechanical energy between bodies. Impact dampers drain vibration into a loose mass~\cite{Masri1965}, percussion machines turn slow motion into impulses~\cite{Babitsky1998}, and frequency up-converting harvesters let a slow striker hit a stiffer transducer that rings at its own frequency~\cite{GuLivermore2011,Serdukova2021}, one of several ways of using nonlinearity to harvest low-frequency vibration~\cite{Cottone2009,Norenberg2023}. The nonsmooth dynamics behind these devices is well charted. Periodic impacting orbits of linear systems are known exactly~\cite{ShawHolmes1983,Natsiavas1993,Pun1998}; the periodic Green's function (PGF) gives the steady response to trains of impulses, represents periodic vibro-impact processes through the impulse and phase of the impacts, and yields the resonances of vibro-impact structures~\cite{Babitsky1998,BabitskyKrupenin1985,BabitskyKrupenin2001,BabitskiiVeprikKrupenin1988,KemberBabitsky1999,Krupenin2010}; and grazing organizes the bifurcations~\cite{Nordmark1991,FredrikssonNordmark1997,diBernardo2008,GoodmanSimpson2026}. Two physical questions remain open for a compliant, multimode receiver. When does a striker transfer the most momentum, and how much of it becomes useful energy? Which properties of the contact matter there?

We answer them for linear bodies with Newtonian impacts by reducing the two impulse--phase conditions of period-one motion to a universal problem with two invariants. Exact consequences follow: the impulse saturates at a kinematic envelope set by a passive impact-damping number; its sensitivity to restitution separates into a geometric and a dissipative factor; the electrical power of the impulse train is bounded by the energy the receiver absorbs; and interference with the directly forced motion decouples impulse and power. Simulations show that stable admissible motion realizes only a minority of the spectral impact resonances. The Supplemental Material (SM), which includes Refs.~\cite{Hairer1993,Baumgarte1972,LeineNijmeijer2004,Johnson1985,ErturkInman2011,Virtanen2020}, gives every derivation, the model of the device and all numerical checks.

\begin{figure*}[t]
\includegraphics[width=\textwidth]{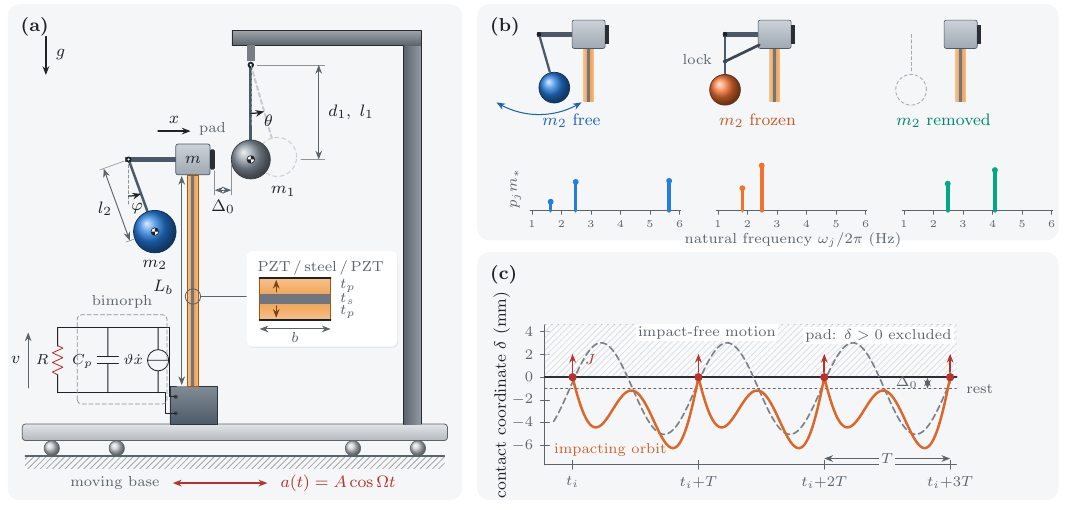}
\caption{(a)~Pendulum-driven piezoelectric harvester. A moving base ($a=A\cos\Omega t$) drives a hammer pendulum (mass $m_1$, angle $\theta$, pivot-to-contact distance $d_1$, pivot-to-center-of-mass distance $l_1$), which strikes the pad on the tip mass $m$ of an upright PZT--steel--PZT bimorph (length $L_b$, tip deflection $x$) across a gap $\Delta_0$ (exaggerated). The bimorph, with series-connected electrodes (black), is a current source $\vartheta\dot x$ in parallel with $C_p$ and drives the load $R$ at voltage $v$. A pendulum $m_2$ (arm $l_2$, angle $\varphi$) hangs from the tip. (b)~The three variants and the contact participations $p_jm_*$ of their short-circuit modes. (c)~Period-one impacting orbit of the frozen variant at 2.10~Hz and $A=0.1$~m/s$^2$, from Eqs.~\eqref{eq:J}--\eqref{eq:circle}: contact coordinate with impacts (solid) and without them (dashed).}
\label{fig:device}
\end{figure*}

\emph{Setting.}---Consider a striker and a receiver, linear between impacts and driven by a base acceleration $a(t)=A\cos\Omega t$:
\begin{equation}
\begin{gathered}
\M\ddot{\bm q}+\C\dot{\bm q}+\K\bm q-\bm\vartheta v=-\bm s\,a,\qquad C_p\dot v+v/R=-\bm\vartheta^{\top}\dot{\bm q},\\
\dot{\bm q}^+=\dot{\bm q}^- - J\,\M^{-1}\bm g,\qquad J=(1+e)\,m_*\dot\delta^-,
\end{gathered}
\label{eq:model}
\end{equation}
with $m_*^{-1}=\bm g^{\top}\M^{-1}\bm g$. The receiver carries an electrical port (voltage $v$, capacitance $C_p$, coupling $\bm\vartheta$, load $R$). The contact coordinate $\delta=\bm g^{\top}\bm q-\Delta_0$ is negative while the gap is open; when it reaches zero with $\dot\delta^->0$, Newton's law with restitution $e$ reverses the approach velocity, $\dot\delta^+=-e\dot\delta^-$ [Fig.~\ref{fig:device}(c)]. Striker and receiver interact only through the contact, so $\M$, $\C$ and $\K$ are block diagonal and $m_*^{-1}=M_1^{-1}+M_2^{-1}$, where $M_1$ and $M_2$ are the impulsive masses of striker and receiver.

\emph{Period-one impulse.}---Let $h(t)$ be the contact displacement after a unit impulse, $\dot{\bm q}(0^+)=\M^{-1}\bm g$. A $T$-periodic train of unit impulses, $T=2\pi/\Omega$, leaves at the contact, just before the next impulse, the displacement and velocity
\begin{equation}
G(\Omega)=\sum_{k\ge1}h(kT),\qquad H(\Omega)=\sum_{k\ge1}\dot h(kT).
\label{eq:GH}
\end{equation}
$G$ is the PGF of the contact at zero delay~\cite{Babitsky1998,KemberBabitsky1999}; we call it the impact compliance. Write the impact-free contact motion as $|D|\cos(\Omega t+\chi)-\Delta_0$ and let $\psi$ be the phase of the impact. Superposing the forced motion and the memory of all earlier impulses, gap closure gives $|D|\cos\psi-JG=\Delta_0$ and Newton's law gives $J=(1+e)m_*(-\Omega|D|\sin\psi-JH)$. These are the impulse--phase conditions of the PGF method~\cite{Babitsky1998,Krupenin2010}. With $j=-\sin\psi$ and $r=\Delta_0/|D|$ they become (\SM{S5})
\begin{gather}
J=J_{\rm env}\,j,\qquad J_{\rm env}=\frac{m_*\Omega|D|}{b},
\label{eq:J}\\
(r+Kj)^2+j^2=1,\qquad K=\frac{m_*\Omega G}{b},
\label{eq:circle}
\end{gather}
where $b=\Lambda+\epsilon$, $\epsilon=(1-e)/[2(1+e)]$, and $\Lambda=\tfrac12+m_*H$ is an impact-damping number. The envelope $J_{\rm env}$ is the impulse of an impact at the instant of fastest forced approach. Equation~\eqref{eq:circle} has a geometric reading [Fig.~\ref{fig:restitution}(a)]: the scaled impulse $j$ is the height at which the line through $(r,0)$ with inverse slope $K$ meets the unit circle. If the gap is smaller than the forced amplitude, $r<1$, one root has $J>0$, $j_+=\Phi_+(K;r)$, where
\begin{equation}
\Phi_\pm(K;r)=\frac{-Kr\pm\sqrt{1+K^2-r^2}}{1+K^2}.
\label{eq:Phi}
\end{equation}
If $r>1$, both roots are positive for $K\le-\sqrt{r^2-1}$. They merge at the algebraic fold $1+K^2=r^2$, with $j=|K|/r>0$; where both orbits are admissible and the fold is nondegenerate, as in the device below, it is a saddle-node of two impacting orbits, not a grazing. For $|K|<\sqrt{r^2-1}$ no impacting period-one orbit exists, and grazing, $j=0$, occurs only at $r=1$. In every sweep of the device below, the stable admissible orbits lie on the upper branch, and the lower branch is unstable.

Since $j\le1$, the impulse never exceeds its envelope. On the upper branch it saturates, $J=J_{\rm env}$, where the line passes through $(0,1)$, i.e., at $K=-r$; for $r>1$ the lower branch then has $j_-=(r^2-1)/(r^2+1)<1$. At saturation $\cos\psi=0$: the forced displacement vanishes at the impact, the forced approach is fastest, and the memory of earlier impulses alone closes the gap, $-JG=\Delta_0$. This is the damped counterpart of the backbone $G_0=-\Delta_0/J$ of free conservative impacting motion~\cite{Babitsky1998}, where $G_0$ is the undamped compliance of Eq.~\eqref{eq:G0}. The two relations share their structure but coincide only as dissipation vanishes, away from poles. In the device, the free conservative motion with the saturated impulse lies 0.3--2\% below the saturation frequency, although $G$ and $G_0$ differ there by 30--140\% (\SM{S7}).

\emph{Impact damping.}---$\Lambda$ is never negative. Drive the passive linear structure with the impulse train alone. Just before an impulse $\dot\delta^-=-JH$, just after it $\dot\delta^+=\dot\delta^--J/m_*$, so each impulse does the work $-J(\dot\delta^-+\dot\delta^+)/2=J^2\Lambda/m_*$, which in the periodic steady state equals the energy dissipated per period by damping and by the load. Hence $\Lambda\ge0$, with equality only without dissipation (\SM{S6}). Per body, $\Lambda=(m_*/M_1)\Lambda_1+(m_*/M_2)\Lambda_2$, with $\Lambda_i\ge0$ defined from each body's own velocity memory. Dissipation caps the envelope, $J_{\rm env}\le m_*\Omega|D|/\Lambda$; it also enters $G$ and $D$.

\begin{figure*}[t]
\includegraphics[width=\textwidth]{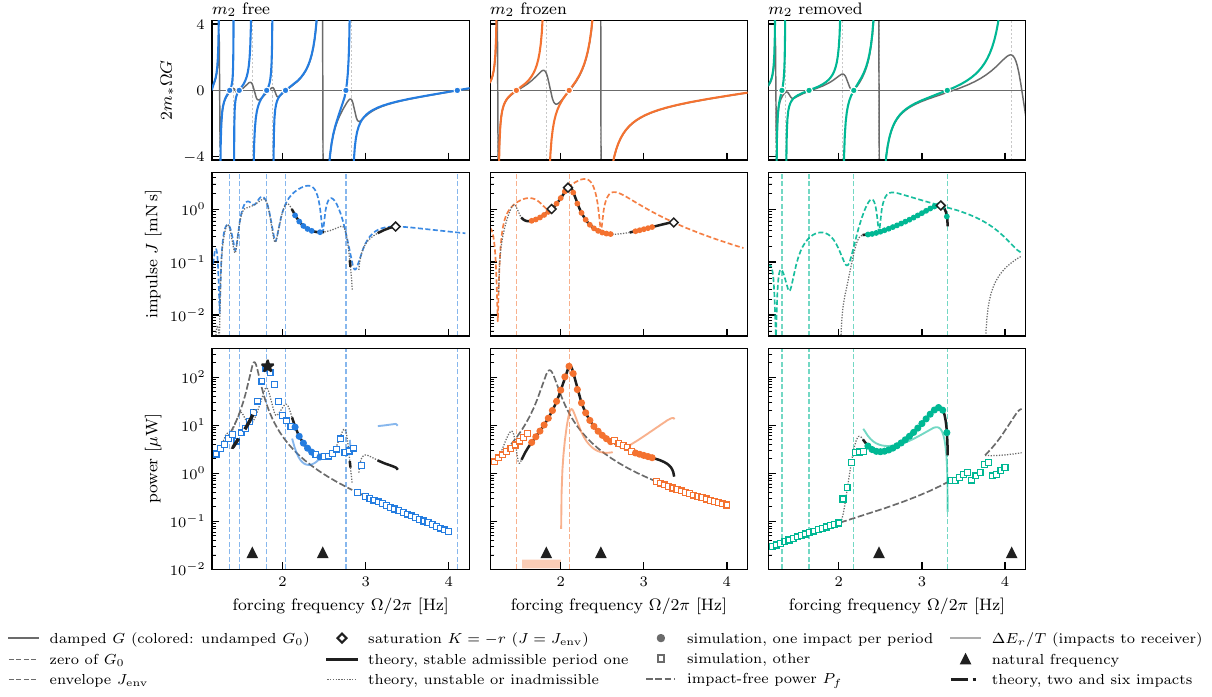}
\caption{Impact compliance, impulse and power for the three variants at $A=0.1$~m/s$^2$. Top: $2m_*\Omega G$, undamped [Eq.~\eqref{eq:G0}, colored] and damped (grey), with poles $\omega_j/n$ (dotted) and zeros of $G_0$ (dots). Middle: impulse of the period-one theory, its envelope $J_{\rm env}$ and the saturation points $K=-r$; dots: simulated impulses. Bottom: power in the load from theory and simulation, impact-free power $P_f$, and energy delivered to the receiver per unit time, $\Delta E_2/T$; the shaded bar marks $\Delta E_2<0$. For the free variant, the theory of orbits with two impacts per period (dash-dotted) and six impacts per two periods (star) is shown. Triangles: natural frequencies; dashed lines: zeros of $G_0$.}
\label{fig:spectra}
\end{figure*}

\begin{figure*}[t]
\includegraphics[width=\textwidth]{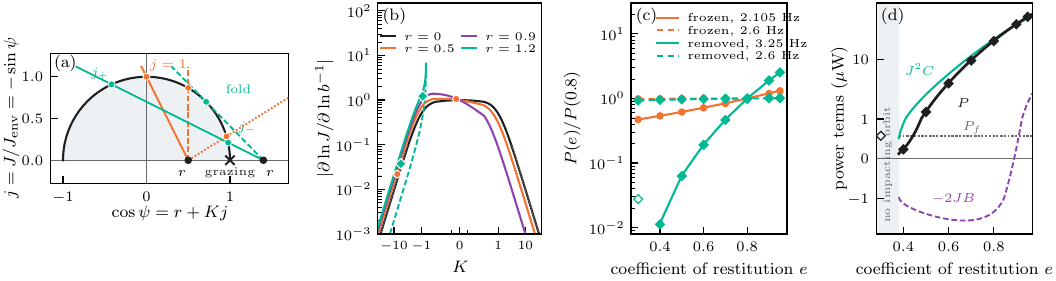}
\caption{(a)~Geometry of Eq.~\eqref{eq:circle}. For $r=0.5$ (orange) the line meets the upper half circle once: $K=0$ (dashed), saturation $K=-r$ (solid), $K=1.6$ (dotted). For $r=1.4$ (green) it meets it twice ($K=-2$, solid) or touches it at the fold (dashed). Grazing is at $(1,0)$. (b)~Geometric factor $\mathcal{E}_\pm$ of Eq.~\eqref{eq:law} for the upper branch (solid) and, for $r=1.2$, the lower one (dashed, absolute value); symbols: the four cases of (c) at $e=0.8$. (c)~Power against restitution, normalized at $e=0.8$, for the frozen variant at 2.105~Hz ($A=0.03$~m/s$^2$, $K\approx-0.04$) and 2.6~Hz ($K\approx-7.6$) and the removed variant at 3.25~Hz (near the fold) and 2.6~Hz ($K\approx-5.6$), at $A=0.1$~m/s$^2$ except the first. Lines: closed form; symbols: simulations, open where the motion is not period-one. (d)~Removed variant at 3.25~Hz: the terms of $P=P_f-2JB+J^2C$, Eq.~\eqref{eq:energy}, from the closed form (lines), and simulated power (diamonds; open: no impacts). Vertical axis linear between $\pm1$~$\mu$W and logarithmic beyond.}
\label{fig:restitution}
\end{figure*}

\emph{Energy and power.}---The impulse is not the energy transfer. If $w$ is the receiver's contact velocity, its impact-free part $w_f$ and the memory $H_2$ of its own impulse train give $w^-=w_f(t_i)-JH_2$, and exactly (\SM{S8})
\begin{equation}
\begin{gathered}
\Delta E_2=-Jw_f(t_i)+J^2\Lambda_2/M_2,\quad P=P_f-2JB+J^2C,\\
J^2C=\eta_{\rm imp}\,\frac{\Lambda_2}{M_2T}\,J_{\rm env}^2\,j^2,\qquad 0\le\eta_{\rm imp}\le1 .
\end{gathered}
\label{eq:energy}
\end{equation}
The first identity is the energy the receiver gains at each impact; the second is the mean power in the load, where $P_f$ is the impact-free power, $C\ge0$ the power of a unit impulse train, and $B$ the overlap of the forced and impact-induced voltages, which depends on the impact phase. Both agree with the closed-form orbits to better than $10^{-10}$. The third bounds the power of the impulse train. Driven by the impulses alone, the receiver absorbs $J^2\Lambda_2/M_2$ per period, by the argument above, and dissipates it in its mechanical damping and in the load, which receives $J^2CT$. The conversion factor $\eta_{\rm imp}=M_2TC/\Lambda_2$ therefore lies between zero and one, and equals one only for a mechanically lossless receiver. The impulse-induced power thus factorizes into envelope and geometry, absorption and electrical conversion. In the device $\eta_{\rm imp}$ is 0.57--0.79 for the frozen and removed variants but only a median 0.35 for the free one, whose pendulum dissipates much of the absorbed energy at its pivot. The forced terms $P_f-2JB$ obey no such bound. For $0<J<2B/C$ impacts lower the power below $P_f$, and where $w_f$ makes $\Delta E_2<0$ they take energy from the receiver [Fig.~\ref{fig:spectra}, bottom]. A larger impulse means more power only when interference is weak.

\emph{Conservative skeleton.}---With mass-normalized modes $\bm\phi_j$ of the short-circuited structure, frequencies $\omega_j$ and contact participations $p_j=(\bm g^{\top}\bm\phi_j)^2$, which sum to $1/m_*$, the sums~\eqref{eq:GH} tend, as damping vanishes, to $H\to-1/(2m_*)$, so $\Lambda\to0$, and
\begin{equation}
G\to G_0(\Omega)=\sum_j\frac{p_j}{2\omega_j}\cot\frac{\pi\omega_j}{\Omega}.
\label{eq:G0}
\end{equation}
Each term with $p_j>0$ increases with $\Omega$ and jumps from $+\infty$ to $-\infty$ at $\Omega=\omega_j/n$, $n=1,2,\dots$ (coincident poles jump together). Hence $G_0$ has exactly one zero between consecutive poles [Fig.~\ref{fig:spectra}, top], the impulsive counterpart of Foster's reactance theorem~\cite{Foster1924}. These zeros are the backbone frequencies at zero clearance; as $rb\to0$, saturation tends to the zeros of the damped $G$, which lie close to them for weak damping. For a single oscillator hitting a stop they give $\Omega=2\omega_1/(2n+1)$, which with the poles form the classical set $\omega_1/\Omega=n/2$~\cite{Ivanov1993,GoodmanSimpson2026}. The conservative limit is not uniform near the poles. Close to $\Omega=\omega_j/n$, the contribution of mode $j$ to the damped $G$ vanishes between extrema $\pm p_j/(4\pi n\zeta_j\omega_j)$, while its velocity memory raises $\Lambda$ by about $m_*p_j/(2\pi n\zeta_j)$, which suppresses the impulse. At a primary resonance ($n=1$) $|D|$ diverges as well, $K$ and $r$ vanish, and the impulse tends to $J_{\rm res}=\pi|f_j|/(\omega_j|\bm g^{\top}\bm\phi_j|)$, with $f_j=\bm\phi_j^{\top}\bm sA$, independently of $e$, damping and gap. This is a harmonic balance. The impulse train has a fundamental harmonic of amplitude $2J/T$, and a bounded response of an isolated, contact-active, directly excited mode requires that harmonic to cancel the resonant forcing, $(2J/T)|\bm g^{\top}\bm\phi_j|=|f_j|$. At subharmonic poles ($n\ge2$) the impulse vanishes with $\zeta_j$ (\SM{S9}).

\emph{Restitution law.}---Restitution enters Eqs.~\eqref{eq:J}--\eqref{eq:circle} only through $b=\Lambda+\epsilon$, and $J_{\rm env}$ and $K$ both scale as $1/b$. Changing $e_2$ to $e_1$ multiplies both by $\gamma=b(e_2)/b(e_1)$, so that exactly $J_\pm(e_1)/J_\pm(e_2)=\gamma\,\Phi_\pm(\gamma K;r)/\Phi_\pm(K;r)$. Locally (\SM{S7}),
\begin{equation}
\frac{\partial\ln J_\pm}{\partial\ln\epsilon}=-\mathcal{E}_\pm\,\frac{\epsilon}{b},\qquad
\mathcal{E}_\pm=\frac{\partial\ln J_\pm}{\partial\ln b^{-1}}=\pm\frac{\Phi_\pm(K;r)}{\sqrt{1+K^2-r^2}} .
\label{eq:law}
\end{equation}
The sensitivity to restitution is thus a product of two factors. The geometric factor $\mathcal{E}_\pm$ depends only on $K$, $r$ and the branch [Fig.~\ref{fig:restitution}(b)]. It equals one at $K=0$ and at saturation, never exceeds two for $r\le1$ (a value approached near grazing), diverges at folds and decays as $(1\mp r)/K^2$ for $|K|\gg1$. The dissipative factor $\epsilon/b\in[0,1]$ is the share of restitution in the total impact damping; it is small whenever structural and electrical losses dominate, $\Lambda\gg\epsilon$, even at $K=0$. The upper branch grows with $e$ and the lower branch falls. A weak dependence on restitution therefore means $|K|\gg1$ or $\Lambda\gg\epsilon$; a strong one requires $|K|\lesssim1$ or a nearby fold, together with $\epsilon\gtrsim\Lambda$.

\emph{Realization.}---We test the theory on the harvester of Fig.~\ref{fig:device}(a). A hammer pendulum ($m_1=19$~g, $d_1=40$~mm) strikes, across $\Delta_0=1$~mm, the tip mass $m=11.8$~g of an upright PZT-5A bimorph. Gravity halves the bimorph's bending stiffness, which doubles its electromechanical coupling coefficient to $\kappa^2=0.17$. A second pendulum ($m_2=24.8$~g, $l_2=24.7$~mm) hangs from the tip; we compare it free, frozen to the tip and removed [Fig.~\ref{fig:device}(b)]. For small motions, Eq.~\eqref{eq:model} becomes
\begin{subequations}
\label{eq:odes}
\begin{align}
J_1\ddot\theta+c_1\dot\theta+m_1gl_1\theta&=-m_1l_1a,\\
(M+m_2)\ddot x+m_2l_2\ddot\varphi+c_b\dot x+kx&=\vartheta v-\Gamma a,\\
J_2\ddot\varphi+m_2l_2\ddot x+c_2\dot\varphi+m_2gl_2\varphi&=-m_2l_2a,\\
C_p\dot v+R^{-1}v&=-\vartheta\dot x,
\end{align}
\end{subequations}
with $\delta=x-d_1\theta-\Delta_0$. Here $J_i$ and $l_i$ are pivot inertias and center-of-mass arms, $M=m+\tfrac{33}{140}m_b$ and $\Gamma=m+m_2+\tfrac38m_b$ ($m_b$ is the beam mass), $k$ is the gravity-softened stiffness, $c_1$, $c_b$, $c_2$ are viscous coefficients and $\kappa^2=\vartheta^2/(kC_p)$; in the frozen variant $\varphi\equiv0$, and in the removed one also $m_2=0$. The full model keeps the geometric nonlinearities, the configuration-dependent impulsive inertia and Newton's law, and is integrated event by event with an energy balance closed to $10^{-9}$ (\SM{S2--S4, S11}). All performance figures are numerical predictions.

\emph{Validation.}---Of 342 steady simulations of the full model (three variants, two amplitudes, 1.2--4~Hz), 96 settle on one impact per period. For the 94 of them with a stable admissible closed-form counterpart, the median power error is 0.23\%, and at most 5.5\% for the 91 within the strain limit of the ceramic; the impulses agree to 2.5\%. Finite-difference Floquet multipliers of the full model match the closed form to 0.5\% (\SM{S11, S12}). The converse fails at 32 of the 126 frequencies where theory predicts a stable admissible orbit. Started from rest, the simulations reach a coexisting impact-free motion (15 cases, all with $r>1$) or motion with several impacts per period, whereas all of 40 random initial states reach the predicted orbit at the resonances of the frozen and removed variants. Such coexisting attractors are common in nonlinear harvesters~\cite{Norenberg2023}.

\emph{Spectra.}---The power peaks of Fig.~\ref{fig:spectra} lie near saturation points, not at natural frequencies. For the frozen variant, $G_0$ vanishes at 2.10~Hz, between the receiver mode (1.83~Hz) and the striker mode (2.48~Hz); saturation occurs at 2.09~Hz, and the theory's impulse and power peak at 2.105 and 2.11~Hz ($j=0.98$), where the simulation gives 169~$\mu$W, 16\% beyond the strain limit. For the removed variant, $r\approx1.05$ at the peak: the impulse saturates at 3.22~Hz on the upper branch, and the branch ends in the fold at 3.31~Hz, not at a grazing point; the zero of $G_0$, raised to 3.38~Hz by the load, lies beyond it. For the free variant the period-one orbit is inadmissible on 1.30--2.12~Hz, so the impulse maxima near the zeros at 1.81 and 2.04~Hz are not realized; a second impact per period is forced instead, as for a single oscillator~\cite{GoodmanSimpson2026}. Equations~\eqref{eq:GH}--\eqref{eq:J} extend to $n$ impacts per period and reproduce these orbits to 0.7--0.8\% in power (\SM{S10}).

\emph{Spectral and realizable resonances.}---For 200 random designs in two variants (400 systems, 2447 pole intervals; \SM{S13}), we matched each zero of $G_0$ to the nearest maximum of the upper-branch impulse in its own interval, at small $r$. In the 229 intervals bounded by natural frequencies, 98\% of the zeros have a maximum, at a median distance of 2\% of the interval width; in intervals bounded by subharmonics, 71--85\% do, at 12--14\%. Realization is much rarer. Of the matched maxima, a stable admissible period-one orbit realizes 36\% between natural frequencies, 17\% in intervals bounded by one subharmonic and 4\% in those bounded by two, where the orbit would spend several natural periods between impacts and cross the stop. The spectrum of $G$ marks where saturation is possible; admissibility and stability decide where period-one motion uses it, mainly between natural frequencies.

\emph{Restitution and fold amplification.}---Figure~\ref{fig:restitution}(c) tests Eq.~\eqref{eq:law}. Raising $e$ from 0.3 to 0.95 multiplies the power by 2.8 for the frozen variant at its resonance ($\mathcal{E}_+=1.06$ and $\epsilon/b=0.23$ at $e=0.8$) and by less than 9\% off resonance ($|K|>3$, $\mathcal{E}_+\le0.11$). Near the fold of the removed variant the power grows 220-fold between $e=0.4$ and 0.95 (216 in the closed form, 224 in simulation), and Eq.~\eqref{eq:energy} explains the number [Fig.~\ref{fig:restitution}(d)]. The impulse grows 7.5-fold because both factors of Eq.~\eqref{eq:law} are large: $\mathcal{E}_+=4.4$ at $e=0.4$, where the orbit is 0.01 from the fold in $1+K^2-r^2$, and $\epsilon/b=0.76$, because $\Lambda=0.068$ is small. The impulse-train power $J^2C$ therefore grows 56-fold. The remaining factor of 3.8 is interference: as the impact phase moves from $-27^\circ$ to $-104^\circ$, $-2JB$ changes from $-1.22$ to $+1.88$~$\mu$W, and at $e=0.4$ the impacts deliver less than the impact-free power, 0.24 against 0.58~$\mu$W. Below $e\approx0.38$ the impacting orbit is lost at the fold. Contact details matter less. A Hertzian contact with hysteretic damping~\cite{HuntCrossley1975,Flores2011} changes the power by a median 0.3--0.4\% and acts mainly through its effective restitution, and higher beam modes act through $\Lambda$, lowering the peak power of the removed variant by 12--15\% (\SM{S14}).

\emph{Internal degree of freedom.}---Freeing the pendulum splits the receiver's participation, 0.33 in one mode, into 0.13 and 0.44 [Fig.~\ref{fig:device}(b)] and adds zeros of $G_0$, but it does not raise the output under the same strain limit. At $A=0.1$~m/s$^2$ the best strain-feasible power is 119~$\mu$W at 2.15~Hz (frozen), 83~$\mu$W at 1.75~Hz (free, three impacts per period) and 23~$\mu$W at 3.2~Hz (removed). The configuration-dependent impulsive mass, which the pendulum was meant to modulate, varies by at most 13\% within the strain limit and changes the delivered energy by a median 0.5\% (\SM{S4, S15}).

\emph{Conclusions.}---For linear striker--receiver pairs with Newtonian impacts, three exact factorizations organize energy transfer by repeated collisions. The impulse is a kinematic envelope, capped by a passive impact-damping number, times a universal function of $K$ and $r$; it saturates when the memory of earlier impacts alone closes the gap. Its sensitivity to restitution is a geometric factor, of order one for $|K|\lesssim1$, divergent at folds and small for $|K|\gg1$, times the share of restitution in the impact damping. The power of the impulse train is the energy the receiver absorbs times a conversion factor bounded by one, and interference with the directly forced motion separates impulse from useful power, as the 220-fold amplification near a fold shows. The conservative zeros of $G$ interlace with the poles and mark where saturation is possible; stability and admissibility decide where it is realized. The results assume constant $e$, contacts shorter than the excited periods, and one impact per period, and multistability means that a predicted orbit need not be reached. A velocity-dependent restitution and a geometric theory for multi-impact orbits are natural next steps.

\FloatBarrier

\begin{acknowledgments}
A.C.J.\ acknowledges the support of the Brazilian National Council for Scientific and Technological Development (CNPq), grant 303324/2026-0, of the Carlos Chagas Filho Research Foundation of Rio de Janeiro State (FAPERJ), grant 204.477/2024, and of the Coordination for the Improvement of Higher Education Personnel (CAPES), Finance Code 001. He also acknowledges the support of the National Institute of Science and Technology -- Smart Structures in Engineering (INCT-EIE), funded by CNPq under grant 406148/2022-8, and of the Minas Gerais State Research Support Foundation (FAPEMIG).

\textit{Use of AI tools.} The author used an AI assistant (Claude, Anthropic) as a research tool. The author conceived the study, posed its questions, chose the physical model, the theoretical and numerical strategy and the validation criteria, and directed each stage of the work. Under this direction, the assistant helped to implement and test the simulation code, to carry out derivations and numerical studies, to search the literature, and to draft and edit the text. The author reviewed and verified the derivations, code, results and text, and takes full responsibility for the content of this article.
\end{acknowledgments}

\section*{Data availability}
The code and data that support the findings of this article are openly available in the SlingshotX repository~\cite{code}, released under the MIT license. It contains the Python package (event-driven simulator of the full model; closed-form period-one and multi-impact orbits with their impulse branches, energy and power decompositions; impact resonances; Hertzian-contact and finite-element receivers), the verification tests, the scripts of all studies with their saved outputs, and the scripts that regenerate Figs.~1--3. An interactive simulator of the device, which runs in a web browser and compares the simulated motion with the closed-form period-one theory, is available at \url{https://americocunhajr.github.io/SlingshotX/simulator/}.

\bibliography{references,letter_extra}

\clearpage
\onecolumngrid
\setcounter{section}{0}
\setcounter{equation}{0}
\setcounter{figure}{0}
\setcounter{table}{0}
\renewcommand{\thesection}{S\arabic{section}}
\renewcommand{\thesubsection}{\thesection.\arabic{subsection}}
\renewcommand{\theequation}{S\arabic{equation}}
\renewcommand{\thefigure}{S\arabic{figure}}
\renewcommand{\thetable}{S\arabic{table}}
\renewcommand{\theHsection}{S\arabic{section}}
\renewcommand{\theHsubsection}{S\arabic{section}.\arabic{subsection}}
\renewcommand{\theHequation}{S\arabic{equation}}
\renewcommand{\theHfigure}{S\arabic{figure}}
\renewcommand{\theHtable}{S\arabic{table}}
\makeatletter
\renewcommand{\p@subsection}{}
\renewcommand{\p@subsubsection}{}
\makeatother

\begin{center}
{\large\bfseries Supplemental Material for\\[2pt] ``Impulse saturation and a restitution law for energy transfer by repeated collisions''\par}
\vspace{8pt}
Americo Cunha Jr.\\[2pt]
{\small Laborat\'orio Nacional de Computa\c{c}\~ao Cient\'ifica -- LNCC, Petr\'opolis, RJ, Brazil\\
Universidade do Estado do Rio de Janeiro -- UERJ, Rio de Janeiro, RJ, Brazil\par}
\vspace{4pt}
{\small References cited here are listed at the end of the Letter above.\par}
\end{center}
\vspace{6pt}

\section{How to read this Supplemental Material}

The Letter states results; this document derives them and documents every number. It is written to be read from the beginning by someone who knows linear vibration theory but has not worked with impacting systems. Sections~\ref{sec:device}--\ref{sec:impacts} describe the physical model. Sections~\ref{sec:p1}--\ref{sec:multi} contain the theory, with every step shown. Sections~\ref{sec:numerics}--\ref{sec:gating} describe the computations that test the theory, and Sec.~\ref{sec:repro} explains how to reproduce them. Equations of the Letter are cited as ``Letter Eq.~(n)''. All performance figures for the device are numerical predictions; no experiment was performed.

Table~\ref{tab:map} maps each claim of the Letter to the section that supports it and to the script that produces the numbers. All scripts are in the public repository SlingshotX~\cite{code}, in the folder \code{SlingshotX-1.0}; outputs are written to \code{studies/out/}.

\begin{table}[!htbp]
\caption{Where each claim of the Letter is derived and computed. Paths are relative to the folder \code{SlingshotX-1.0} of the repository~\cite{code}; scripts are in \code{studies/} unless a path is given.}
\label{tab:map}
\begin{ruledtabular}
\begin{tabular}{p{0.42\linewidth}p{0.14\linewidth}p{0.36\linewidth}}
Claim in the Letter & Derivation & Computation \\
\hline
Closed-form period-one orbit, Letter Eqs.~(2)--(5) & Sec.~\ref{sec:p1} & \code{src/slingshot/linear.py} \\
Branches, fold, grazing, saturation & Sec.~\ref{sec:law} & \code{s9\_energy\_power.py}, \code{tests/} \\
$\Lambda\ge0$, per-body decomposition & Sec.~\ref{sec:lambda} & \code{tests/test\_structure.py} \\
Saturation against the backbone & Sec.~\ref{sec:law} & \code{s12\_fold\_and\_conversion.py} \\
Restitution law, geometric and dissipative factors, Letter Eq.~(8) & Sec.~\ref{sec:law} & \code{s2\_restitution.py}, \code{s8c\_restitution\_law.py}, \code{s12\_fold\_and\_conversion.py} \\
Fold-induced amplification, Letter Fig.~3(d) & Secs.~\ref{sec:fold}, \ref{sec:energy} & \code{s12\_fold\_and\_conversion.py} \\
Energy and power identities, conversion bound, Letter Eq.~(6) & Sec.~\ref{sec:energy} & \code{s9\_energy\_power.py}, \code{s12\_fold\_and\_conversion.py}, \code{tests/test\_structure.py} \\
Interlacing, poles, Letter Eq.~(7) & Sec.~\ref{sec:resonances} & \code{s4\_figures.py}, \code{s6\_resonance\_shift.py} \\
Multi-impact orbits of the free variant & Sec.~\ref{sec:multi} & \code{s5\_bifurcation.py} \\
Accuracy, accessibility, convergence & Secs.~\ref{sec:numerics}, \ref{sec:validation} & \code{s1\_frequency\_sweep.py}, \code{s11\_numerical\_checks.py} \\
Random designs, one-to-one matching & Sec.~\ref{sec:generality} & \code{s8\_generality.py}, \code{s10\_resonance\_matching.py}, \code{s10b\_matched\_validity.py} \\
Hertzian contact, FE beam, friction & Sec.~\ref{sec:robust} & \code{s7\_robustness.py}, \code{s7b\_mechanisms.py}, \code{s7c\_fe\_small\_gap.py} \\
Internal degree of freedom, inertia modulation & Secs.~\ref{sec:impacts}, \ref{sec:gating} & \code{s3\_gating.py}, \code{s11\_numerical\_checks.py} \\
\end{tabular}
\end{ruledtabular}
\end{table}

\paragraph*{Notation.} Bold lower-case letters are column vectors and sans-serif capitals are matrices. A superscript ${}^-$ or ${}^+$ denotes a value just before or just after an impact. Table~\ref{tab:notation} lists the symbols used repeatedly. Two symbols need care: $\vartheta$ (scalar) is the piezoelectric coupling of the beam and $\bm\vartheta$ its vector form, whereas the impact phase is $\psi$; and $\kappa^2$ is the electromechanical coupling coefficient, whereas the restitution ratio factor is $\gamma$. Subscripts 1 and 2 refer to the striker and the receiver.

\begin{table}[!htbp]
\caption{Symbols used repeatedly.}
\label{tab:notation}
\begin{ruledtabular}
\begin{tabular}{p{0.19\linewidth}p{0.73\linewidth}}
$\theta,\ x,\ \varphi$ & striker angle, tip deflection, angle of the internal pendulum \\
$a(t)=A\cos\Omega t$; $T$ & horizontal base acceleration; forcing period $T=2\pi/\Omega$ \\
$\M,\ \C,\ \K$; $\bm s$ & linearized mass, damping and stiffness matrices; horizontal mass moments \\
$v,\ C_p,\ R$; $\vartheta$ & voltage, capacitance and load resistance; piezoelectric coupling of the beam \\
$\delta$, $\Delta_0$; $\bm g$ & contact coordinate (negative while the gap is open) and gap at rest; contact gradient \\
$m_*$; $M_1$, $M_2$; $e$; $J$ & effective contact mass; impulsive masses of striker and receiver; restitution coefficient; impulse \\
$\bm z$; $\As$; $\Ph$ & state $(\bm q,\dot{\bm q},v)$; state matrix; one-period transition matrix $e^{\As T}$ \\
$h(t)$; $G$, $H$ & contact impulse response; impact compliance and velocity memory [Letter Eq.~(2)] \\
$\Lambda$; $b$; $K$ & impact-damping number $\tfrac12+m_*H$; restitution factor $\Lambda+\tfrac{1-e}{2(1+e)}$; detuning $m_*\Omega G/b$ \\
$D=|D|e^{i\chi}$; $\psi$; $r$ & complex amplitude of the impact-free contact motion; impact phase; gap ratio $\Delta_0/|D|$ \\
$J_{\rm env}$; $j$; $\Phi_\pm$ & envelope $m_*\Omega|D|/b$; scaled impulse $J/J_{\rm env}=-\sin\psi$; branch functions [Letter Eq.~(5)] \\
$\Delta E_2$; $\Lambda_2$; $P_f$, $B$, $C$ & receiver energy gain per impact; receiver impact-damping number; power coefficients [Letter Eq.~(6)] \\
$\omega_j$, $\bm\phi_j$, $p_j$; $G_0$ & modal frequencies, mass-normalized modes, modal contact participations; undamped impact compliance \\
\end{tabular}
\end{ruledtabular}
\end{table}

\paragraph*{Terminology.} We distinguish six properties of a candidate period-one orbit. \emph{Algebraic existence}: the gap condition has a real root. \emph{Positive impulse}: the root has $J>0$, i.e., the bodies approach at the impact. \emph{Admissibility}: the gap stays open between impacts. \emph{Stability}: all Floquet multipliers lie inside the unit circle. \emph{Strain feasibility}: the peak strain of the ceramic stays below its limit. \emph{Accessibility}: the orbit is reached from a given initial state, for instance rest. A ``valid'' orbit is admissible and stable. The \emph{modal contact participation} of mode $j$ is $p_jm_*$, the share of the contact compliance $1/m_*$ carried by that mode.

\section{The device and its parameters}
\label{sec:device}

\subsection{Origin and layout}
The device (Letter Fig.~1) is a piezoelectric version of a pendulum-slingshot mechanism, in which a pendulum strikes a spring-mounted cart that carries a second pendulum. The cart and spring are replaced by the tip mass and the bending stiffness of a piezoelectric cantilever, so that the energy the striker delivers is converted into electrical energy. Everything is mounted on a common base that moves horizontally with acceleration $a(t)$. The coordinates are measured relative to the base: the striker angle $\theta$ (positive when the striker moves along $+x$), the tip deflection $x$ (positive towards the striker), and the angle $\varphi$ of the internal pendulum from the downward vertical.

\subsection{Piezoelectric bimorph}
The receiver is a symmetric bimorph: two PZT-5A layers of thickness $t_p=0.127$~mm bonded to a steel shim of thickness $t_s=0.10$~mm, width $b=10$~mm, with full-length electrodes connected in series. Table~\ref{tab:material} lists the constants. Plane-stress constants are used: $\bar e_{31}=d_{31}/s_{11}^E$ and $\bar\varepsilon_{33}^S=\varepsilon_{33}^T-d_{31}^2/s_{11}^E$~\cite{ErturkInman2011}. The short-circuit bending stiffness of the composite section is
\begin{equation}
EI=b\left[\frac{E_st_s^3}{12}+\frac{2E_p}{3}\left(\Big(\frac{t_s}{2}+t_p\Big)^3-\Big(\frac{t_s}{2}\Big)^3\right)\right],\qquad E_p=1/s_{11}^E,
\end{equation}
which gives $EI=2.370\times10^{-3}$~N\,m$^2$ and a mass per unit length $\mu_b=b(\rho_st_s+2\rho_pt_p)=27.5$~g/m.

\begin{table}[!htbp]
\caption{Material and geometric constants of the bimorph (typical datasheet values for PZT-5A on steel).}
\label{tab:material}
\begin{ruledtabular}
\begin{tabular}{llll}
$s_{11}^E$ & $16.4\times10^{-12}$ m$^2$/N & $E_s$ (steel) & 200 GPa \\
$d_{31}$ & $-171\times10^{-12}$ C/N & $\rho_s$ & 7850 kg/m$^3$ \\
$\varepsilon_{33}^T/\varepsilon_0$ & 1700 & $\rho_p$ & 7750 kg/m$^3$ \\
$t_p$ (each layer) & 0.127 mm & $t_s$ & 0.10 mm \\
$b$ & 10 mm & $L_b$ & 89.8 mm (set by $\lambda_g=0.5$) \\
\end{tabular}
\end{ruledtabular}
\end{table}

\subsection{Single-mode reduction of the beam}
The beam is reduced to one Rayleigh--Ritz mode with the static cantilever shape
\begin{equation}
w(s,t)=x(t)\,\Psi(\xi),\qquad \Psi(\xi)=\tfrac12\xi^2(3-\xi),\qquad \xi=s/L_b,
\end{equation}
normalized so that the generalized coordinate $x$ is the tip deflection. This shape is exact for a tip load and accurate when the tip mass dominates the beam mass (here $m=11.8$~g against $\mu_bL_b=2.47$~g; Sec.~\ref{sec:fe} checks the reduction against a finite-element model). The reduced quantities follow from the integrals in Table~\ref{tab:shape}.

\begin{table}[!htbp]
\caption{Shape integrals of $\Psi(\xi)=\xi^2(3-\xi)/2$ and the quantities they define. All are exact rationals; the test suite checks them by quadrature.}
\label{tab:shape}
\begin{ruledtabular}
\begin{tabular}{lll}
Integral & Value & Quantity \\
\hline
$\int_0^1\Psi^2\,d\xi$ & $33/140$ & modal mass of the beam, $\tfrac{33}{140}\mu_bL_b$ \\
$\int_0^1\Psi\,d\xi$ & $3/8$ & participation of the beam mass in base motion, $\Gamma_b=\tfrac38\mu_bL_b$ \\
$\int_0^1(\Psi'')^2\,d\xi$ & $3$ & bending stiffness, $k_b=3EI/L_b^3$ \\
$\int_0^1(\Psi')^2\,d\xi$ & $6/5$ & axial shortening of the tip, $\zeta=6/(5L_b)$ \\
$\int_0^1(1-\xi)(\Psi')^2\,d\xi$ & $3/8$ & geometric stiffness due to self weight, $\tfrac38\mu_bg$ \\
$\Psi'(1)$ & $3/2$ & tip slope per unit tip deflection (piezoelectric coupling) \\
$\Psi''(0)$ & $3$ & root curvature per unit tip deflection (strain) \\
\end{tabular}
\end{ruledtabular}
\end{table}

\paragraph*{Gravity softening.} The beam stands upright, so gravity compresses it. When the tip deflects by $x$ it drops by $\tfrac12\zeta x^2$; a beam element at height $s$ drops by $\tfrac12\int_0^s(w')^2ds'$. The potential energy of the tip load $(m+m_2)g$ and of the self weight therefore contains the negative quadratic terms
\begin{equation}
V_g=-\tfrac12\Big[g\zeta(m+m_2)+\tfrac38\mu_bg\Big]x^2\equiv-\tfrac12k_gx^2,
\end{equation}
where the self-weight coefficient follows from $\tfrac12\mu_bg\int_0^{L_b}(L_b-s)(w')^2ds=\tfrac12\mu_bgx^2\int_0^1(1-\xi)(\Psi')^2d\xi$. The short-circuit stiffness is $k=k_b-k_g$, and $\lambda_g=k_g/k_b$ measures the distance to buckling. The baseline sets $\lambda_g=0.5$, which fixes the beam length at $L_b=89.8$~mm. Because the electromechanical coupling coefficient is $\kappa^2=\vartheta^2/(kC_p)$, halving $k$ doubles $\kappa^2$. When $m_2$ is removed the tip load drops, $k_g$ falls and $k$ rises; this is why the removed variant is stiffer (Table~\ref{tab:modes}).

\paragraph*{Electromechanical coupling.} With full-length electrodes, the charge collected by each layer is proportional to the difference of slopes between the ends, $w'(L_b)-w'(0)=x\Psi'(1)/L_b$. For the series connection,
\begin{equation}
\vartheta=|\bar e_{31}|\,b\,z_p\,\frac{\Psi'(1)}{L_b},\qquad C_p=\frac{\bar\varepsilon_{33}^Sb\,L_b}{2t_p},\qquad z_p=\frac{t_s+t_p}{2},
\end{equation}
which give $\vartheta=1.977\times10^{-4}$~N/V and $C_p=46.9$~nF. The load is matched to the beam, $R=1/(\omega_bC_p)=1.07$~M$\Omega$, where $\omega_b=\sqrt{k/M}$ and $M=m+\tfrac{33}{140}\mu_bL_b$.

\paragraph*{Strain limit.} The peak surface strain at the clamp is $\varepsilon=(t_s/2+t_p)\Psi''(0)x/L_b^2$. We take $\varepsilon_{\rm lim}=5\times10^{-4}$ as the admissible strain of the ceramic under repeated loading, which gives $x_{\rm lim}=7.59$~mm. Simulations whose peak strain exceeds this value are flagged as strain-invalid (Sec.~\ref{sec:numerics}).

\subsection{Pendulums}
Both pendulums are modeled as a solid steel sphere centered at the end of a uniform rod, with mass $m_i$, pivot-to-center-of-mass distance $l_i$ and moment of inertia $J_i$ about the pivot. The striker has a 18~g sphere on a 1~g rod with contact arm $d_1=40$~mm, so $m_1=19$~g, $l_1=38.9$~mm and $J_1=2.98\times10^{-5}$~kg\,m$^2$; its impulsive mass at the contact is $J_1/d_1^2=18.6$~g. The internal pendulum has $m_2=24.8$~g, $l_2=24.7$~mm and $\rho_2=m_2l_2^2/J_2=0.944$. The pivots have light viscous damping (ratio 0.5\% of critical).

\subsection{Design rationale and baseline}
The design is fixed by dimensionless targets: the striker-to-receiver impulsive mass ratio $\mu_1=J_1/(d_1^2M)=1.5$, the internal-to-receiver mass ratio $\mu_2=m_2/M=2$, the gravity ratio $\lambda_g=0.5$ and the matched load, $\alpha_e=1/(\omega_bRC_p)=1$. The first two make the mass-matching angle $\varphi^*$ (Sec.~\ref{sec:impacts}) reachable at a moderate swing, which the original ``inertia-gating'' concept needed. The centimeter-scale pendulums put the natural frequencies at 1.6--5.6~Hz, the band of human motion, vehicles and civil structures. The restitution coefficient $e=0.8$ represents a steel sphere on a hard polymer pad. Table~\ref{tab:baseline} lists the baseline and Table~\ref{tab:modes} the modal data of the three variants.

\begin{table}[!htbp]
\caption{Baseline parameters.}
\label{tab:baseline}
\begin{ruledtabular}
\begin{tabular}{llll}
beam length $L_b$ & 89.8 mm & tip mass $m$ & 11.84 g \\
beam mass $\mu_bL_b$ & 2.47 g & receiver mass $M=m+\tfrac{33}{140}\mu_bL_b$ & 12.42 g \\
$k_b$, $k_g$, $k$ & 9.82, 4.91, 4.91 N/m & $f_b=\sqrt{k/M}/2\pi$ & 3.16 Hz \\
$\vartheta$ & $1.977\times10^{-4}$ N/V & $C_p$, $R$ & 46.9 nF, 1.07 M$\Omega$ \\
$\kappa^2=\vartheta^2/(kC_p)$ & 0.170 & beam damping ratio $\zeta_b$ & 1\% \\
striker $m_1$, $d_1$, $l_1$ & 19.0 g, 40 mm, 38.9 mm & impulsive mass $J_1/d_1^2$ & 18.63 g \\
internal $m_2$, $l_2$, $\rho_2$ & 24.85 g, 24.7 mm, 0.944 & pivot damping ratios & 0.5\% \\
gap $\Delta_0$ & 1.0 mm & restitution $e$ & 0.8 \\
strain limit $\varepsilon_{\rm lim}$ & $5\times10^{-4}$ & deflection at the strain limit $x_{\rm lim}$ & 7.59 mm \\
pad half-height & 5 mm & mass-matching angle $\varphi^*$ & $27.0^\circ$ \\
\end{tabular}
\end{ruledtabular}
\end{table}

\begin{table}[!htbp]
\caption{Short-circuit natural frequencies $\omega_j/2\pi$ and modal contact participations $p_jm_*$ (Sec.~\ref{sec:resonances}) of the linearized pair. The striker mode is shared by all variants.}
\label{tab:modes}
\begin{ruledtabular}
\begin{tabular}{lll}
Variant & Frequencies (Hz) & $p_jm_*$ \\
\hline
$m_2$ free & 1.635, 2.483 (striker), 5.648 & 0.134, 0.426, 0.441 \\
$m_2$ frozen & 1.827, 2.483 (striker) & 0.333, 0.667 \\
$m_2$ removed & 2.483 (striker), 4.080 & 0.400, 0.600 \\
\end{tabular}
\end{ruledtabular}
\end{table}

\section{Equations of motion}
\label{sec:eom}

\subsection{Lagrangian}
The tip moves on the curve $(x,-\tfrac12\zeta x^2)$, so the tip mass and the pivot of $m_2$ have velocity $(\dot x,-\zeta x\dot x)$. The internal pendulum's center of mass sits at the tip plus $l_2(\sin\varphi,-\cos\varphi)$. Adding the beam's modal inertia (its vertical inertia and curvature nonlinearity are $O(x^2/L_b^2)$ corrections and are neglected) gives the kinetic energy
\begin{equation}
T=\tfrac12J_1\dot\theta^2+\tfrac12M_{xx}\dot x^2+M_{x\varphi}\dot x\dot\varphi+\tfrac12J_2\dot\varphi^2,
\label{eq:T}
\end{equation}
with
\begin{equation}
M_{xx}=M+m_2+(m+m_2)\zeta^2x^2,\qquad M_{x\varphi}=m_2l_2(\cos\varphi-\zeta x\sin\varphi).
\end{equation}
The potential energy, with $g$ the gravitational acceleration, is
\begin{equation}
V=\tfrac12k_bx^2+gS_v,\qquad S_v=-m_1l_1\cos\theta-\tfrac12\big[\zeta(m+m_2)+\tfrac38\mu_b\big]x^2-m_2l_2\cos\varphi .
\end{equation}
The horizontal base acceleration acts through the generalized forces $-a(t)\,\partial S_h/\partial\bm q$, with the horizontal mass moment
\begin{equation}
S_h=m_1l_1\sin\theta+(\Gamma_b+m+m_2)x+m_2l_2\sin\varphi .
\end{equation}
Keeping the exact kinetic energy of the tip masses keeps the mass matrix positive definite in every state. The terms of order $\zeta x$ in Eq.~\eqref{eq:T} couple the pendulum tension to the beam; they are what produces the near-buckling amplification $1/(1-\lambda_g)$ of the coupling.

\subsection{Damping and electrical branch}
Viscous torques $-c_1\dot\theta$ and $-c_2\dot\varphi$ act at the pivots and a force $-c_b\dot x$ on the beam, with $c_b=2\zeta_b\sqrt{k(M+m_2)}$, $c_i=2\zeta_iJ_i\omega_i$ and $\omega_i=\sqrt{m_igl_i/J_i}$. The piezoelectric force $\vartheta v$ acts on the $x$ equation, and the circuit obeys
\begin{equation}
C_p\dot v+\frac{v}{R}+\vartheta\dot x=0 .
\label{eq:circuit}
\end{equation}
Lagrange's equations then read $\M(\bm q)\ddot{\bm q}+\bm f(\bm q,\dot{\bm q})+\partial V/\partial\bm q=-a\,\partial S_h/\partial\bm q-\C\dot{\bm q}+\bm\vartheta v$, where $\bm f$ collects the velocity-quadratic terms. The implementation is checked against an independent symbolic derivation from body kinematics (25 random states per variant, with tilt, forcing, voltage and contact force; \code{tests/test\_eom\_sympy.py}).

\subsection{Variants}
In the frozen variant $\varphi\equiv0$ and $m_2$ moves rigidly with the tip, so $\bm q=(\theta,x)$. In the removed variant $m_2=0$, which also removes its gravity load from $k_g$.

\subsection{Energy ledger}
To check every simulation, the state is augmented with running integrals of the power flows: the work of the base forces on the striker and on the receiver, the viscous dissipation in each, the energy dissipated in the load, and the work of persistent-contact forces. With $E=T+V+\tfrac12C_pv^2$ the total energy, the balance
\begin{equation}
E(t)-E(0)=W_{\rm base}-D_{\rm visc}-\int_0^t\frac{v^2}{R}\,dt'-\sum_{\rm impacts}\tfrac12(1-e^2)m_*(\dot\delta^-)^2
\end{equation}
must hold exactly. We normalize its residual by the largest, over the run, of the cumulative input work $|W_{\rm base}|$, the dissipated energy including impact losses, and the stored energy $|E|$; this relative residual is below $10^{-9}$ in every simulation reported. It is a stringent global test of the integrator, the event location and the impact law.

\section{Contact, impacts and the single-impact transfer}
\label{sec:impacts}

\subsection{Gap and impact law}
The pad is a vertical frictionless plane, so the contact normal is horizontal. The contact coordinate is
\begin{equation}
\delta=x-d_1\sin\theta-\Delta_0,
\end{equation}
negative while the gap is open; contact occurs at $\delta=0$, and the bodies approach when $\dot\delta>0$. Newton's law states that the relative normal velocity reverses and shrinks, $\dot\delta^+=-e\dot\delta^-$. In generalized coordinates the impulsive Lagrange equations give the velocity jump $\M\,\Delta\dot{\bm q}=-J\nabla\delta$, with $J>0$ the magnitude of the normal impulse. Projecting on $\nabla\delta$,
\begin{equation}
\Delta\dot\delta=-J\,\nabla\delta^\top\M^{-1}\nabla\delta=-\frac{J}{m_*}\quad\Rightarrow\quad J=(1+e)\,m_*\dot\delta^-,\qquad m_*^{-1}=\nabla\delta^\top\M^{-1}\nabla\delta .
\label{eq:newton_sm}
\end{equation}
The kinetic energy lost in the impact is
\begin{equation}
T^--T^+=J\dot\delta^--\frac{J^2}{2m_*}=\tfrac12(1-e^2)\,m_*(\dot\delta^-)^2 .
\end{equation}

\subsection{Impulsive masses}
Because the striker and the receiver are coupled only through the contact, $\M$ is block diagonal and $m_*^{-1}=M_1^{-1}+M_2^{-1}$, with the striker's impulsive mass $M_1=J_1/(d_1\cos\theta)^2$ and the receiver's $M_2=1/(\M_R^{-1})_{xx}$, where $\M_R$ is the receiver block of the mass matrix. With the kinetic energy of Sec.~\ref{sec:eom},
\begin{equation}
M_2(x,\varphi)=M+m_2+(m+m_2)\zeta^2x^2-\frac{m_2^2l_2^2}{J_2}\big(\cos\varphi-\zeta x\sin\varphi\big)^2 .
\label{eq:M2full}
\end{equation}
At $x=0$ this reduces to $M_2(\varphi)=M+m_2(1-\rho_2\cos^2\varphi)$, $\rho_2=m_2l_2^2/J_2$. A hanging pendulum contributes only $m_2(1-\rho_2)$, because an impulse on its pivot mostly rotates it; a horizontal pendulum contributes its full mass. The mass-matching angle $\varphi^*$, where $M_2(\varphi^*)=J_1/d_1^2$, is $27.0^\circ$ for the baseline.

\subsection{Energy exchanged in one impact}
Let $u$ and $w$ be the contact velocities of the striker and of the receiver along $+x$, so that $\dot\delta=w-u$. The impulse changes $u$ by $+J/M_1$ and $w$ by $-J/M_2$, and the kinetic energies change by
\begin{equation}
\Delta K_1=Ju^-+\frac{J^2}{2M_1},\qquad \Delta K_2=-Jw^-+\frac{J^2}{2M_2}.
\label{eq:dK}
\end{equation}
The energy the receiver gains depends on its own velocity before the impact, $w^-$, to first order, and on its inertia only through $J$ and $M_2$.

\paragraph*{Proposition S1 (capture bound).} For a striker arriving with contact velocity $u$, the fraction of its kinetic energy $\tfrac12M_1u^2$ transferred to the receiver, maximized over the receiver's velocity $w^-$, is
\begin{equation}
\eta_{\max}=\frac{1+e}{2+(1-e)\mu},\qquad \mu=\frac{M_1}{M_2},
\end{equation}
attained at $w^-/u=(c-1)/(c-2)$ with $c=(1+e)\mu/(1+\mu)$.

\emph{Proof.} Write $\varrho=w^-/u$. With $J=(1+e)m_*(w^--u)$ and $m_*/M_2=\mu/(1+\mu)$, Eq.~\eqref{eq:dK} gives $\Delta K_2/(\tfrac12M_1u^2)=(2/\mu)\big[\tfrac12c^2(\varrho-1)^2-c(\varrho-1)\varrho\big]$. This is a quadratic in $\varrho$ with leading coefficient $(2/\mu)(c^2/2-c)<0$, because $0<c<2$. Setting its derivative to zero gives the maximizer, and substituting it gives $\eta_{\max}$. $\square$

For $e=1$ the bound is 1 for every mass ratio: a receiver moving with the right phase can absorb all the striker's energy without mass matching. For a receiver at rest ($\varrho=0$) the classical value $(1+e)^2\mu/(1+\mu)^2$ is recovered, which is stationary at $\mu=1$.

\subsection{How large can the inertia modulation be?}
\label{sec:gatingbound}
The original idea behind the internal pendulum was to use $\varphi$ to switch $M_2$ between impacts. The swing is limited by the ceramic. A pendulum at angle $\varphi$ pulls the tip horizontally with a force of about $m_2g\sin\varphi\cos\varphi$; the beam resists with $kx$, and $|x|\le x_{\lim}$. A quasi-static balance therefore suggests
\begin{equation}
|\sin\varphi|\lesssim s_{\rm adm}\equiv\frac{kx_{\lim}}{m_2g}=0.153\qquad(\varphi_{\rm adm}\approx8.8^\circ).
\end{equation}
This is an estimate, not a dynamical bound: inertial forces can make the swing larger or smaller. It is checked a posteriori: every strain-admissible simulation has $|\varphi|<8.0^\circ$ at its impacts (Sec.~\ref{sec:gating}). Over the box $|x|\le x_{\lim}$, $|\sin\varphi|\le s_{\rm adm}$, the full expression~\eqref{eq:M2full} varies by at most 13.2\% of $M$. The angle-only expression $m_2\rho_2\sin^2\varphi$ accounts for 4.4\% and the term in $\zeta^2x^2$ for 3.0\%; the rest comes from the bilinear term $2m_2\rho_2\zeta x\varphi$, which is of the same order. The matched angle $27^\circ$ lies far outside the box.

\section{Period-one impacting orbits in closed form}
\label{sec:p1}

This section derives Letter Eqs.~(2)--(4) and describes how existence, admissibility, stability and power are obtained. The construction is the periodic Green's function method of Babitsky and co-workers~\cite{Babitsky1998,BabitskyKrupenin2001,KemberBabitsky1999}, written in state-space form.

\subsection{Linearized system}
For small angles and deflections, the equations of motion between impacts reduce to the four ordinary differential equations of Letter Eq.~(9),
\begin{align}
J_1\ddot\theta+c_1\dot\theta+m_1gl_1\theta&=-m_1l_1\,a(t),\\
(M+m_2)\ddot x+m_2l_2\ddot\varphi+c_b\dot x+kx-\vartheta v&=-(\Gamma_b+m+m_2)\,a(t),\\
J_2\ddot\varphi+m_2l_2\ddot x+c_2\dot\varphi+m_2gl_2\varphi&=-m_2l_2\,a(t),\\
C_p\dot v+v/R+\vartheta\dot x&=0,
\end{align}
with $\Gamma_b=\tfrac38\mu_bL_b$ (the Letter writes $\Gamma=\Gamma_b+m+m_2$ and $m_b=\mu_bL_b$). They follow from Sec.~\ref{sec:eom} by keeping terms linear in $(\theta,x,\varphi,v)$. The gravity restoring term of the internal pendulum, $m_2gl_2\varphi$, appears in its own equation, while its static load on the beam is already contained in $k=k_b-k_g$. In matrix form, for the free variant, with $\bm q=(\theta,x,\varphi)$,
\begin{equation}
\M=\begin{pmatrix}J_1&0&0\\0&M+m_2&m_2l_2\\0&m_2l_2&J_2\end{pmatrix},\quad
\K=\mathrm{diag}(m_1gl_1,\,k,\,m_2gl_2),\quad
\C=\mathrm{diag}(c_1,c_b,c_2),
\end{equation}
\begin{equation}
\bm s=(m_1l_1,\ \Gamma_b+m+m_2,\ m_2l_2),\qquad \bm g=(-d_1,1,0),\qquad \bm\vartheta=(0,\vartheta,0).
\end{equation}
The frozen variant keeps the first two coordinates with $\M=\mathrm{diag}(J_1,M+m_2)$; the removed variant has $\M=\mathrm{diag}(J_1,M)$, $\bm s=(m_1l_1,\Gamma_b+m)$, and its own $k$. The linearization is tested by comparing $\As$ below with the numerical Jacobian of the full model.

In first-order form, with $\bm z=(\bm q,\dot{\bm q},v)\in\mathbb R^{2n+1}$,
\begin{equation}
\dot{\bm z}=\As\bm z+\bm b_fa(t),\qquad
\As=\begin{pmatrix}0&\I&0\\-\M^{-1}\K&-\M^{-1}\C&\M^{-1}\bm\vartheta\\0&-\bm\vartheta^\top/C_p&-1/(RC_p)\end{pmatrix},\qquad
\bm b_f=\begin{pmatrix}0\\-\M^{-1}\bm s\\0\end{pmatrix}.
\label{eq:state}
\end{equation}
The contact displacement and velocity are linear functionals of the state,
\begin{equation}
\delta+\Delta_0=\cpos\cdot\bm z,\quad \cpos=(\bm g,\bm0,0);\qquad \dot\delta=\cvel\cdot\bm z,\quad \cvel=(\bm0,\bm g,0).
\end{equation}
Note that $\cpos^\top\As=\cvel^{\top}$ and $\cpos\cdot\bm b_f=0$. An impact with impulse $J$ maps
\begin{equation}
\bm z^+=\bm z^--J\bm b,\qquad \bm b=(\bm0,\M^{-1}\bm g,0),\qquad \cvel\cdot\bm b=1/m_* .
\end{equation}

\subsection{Forced response and the memory of past impacts}
The impact-free steady response to $a(t)=A\cos\Omega t$ is
\begin{equation}
\bm z_f(t)=\mathrm{Re}\big[\bm Ze^{i\Omega t}\big],\qquad \bm Z=(i\Omega\I-\As)^{-1}\bm b_fA .
\end{equation}
Its contact displacement is $\mathrm{Re}[De^{i\Omega t}]$ with $D=\cpos\cdot\bm Z=|D|e^{i\chi}$, and its contact velocity is $\mathrm{Re}[i\Omega De^{i\Omega t}]$.

Suppose the motion is $T$-periodic with one impact per period, at times $t_i+kT$, all with the same impulse $J$. By linearity,
\begin{equation}
\bm z(t)=\bm z_f(t)-J\sum_{k\ge0}e^{\As(t-t_i+kT)}\bm b\ \ \text{for}\ t_i<t<t_i+T ,
\end{equation}
and just before the next impact
\begin{equation}
\bm z^-=\bm z_f(t_i)-J\bm w,\qquad \bm w=\sum_{k\ge1}\Ph^k\bm b=(\I-\Ph)^{-1}\Ph\bm b,\qquad \Ph=e^{\As T}.
\label{eq:w}
\end{equation}
The series converges when every eigenvalue of $\As$ has a negative real part, i.e., when the coupled electromechanical system is asymptotically stable. This holds here because the system is passive and its dissipation (viscous elements and load) reaches every mode; the eigenvalues are those of the coupled system, not the uncoupled mechanical poles and the electrical pole $-1/(RC_p)$, which coupling moves. The same condition guarantees that the periodic steady response exists and is unique.

\paragraph*{Impact compliance and velocity memory.} With the contact impulse response $h(t)=\cpos\cdot e^{\As t}\bm b$ and $\dot h(t)=\cvel\cdot e^{\As t}\bm b$,
\begin{equation}
G\equiv\cpos\cdot\bm w=\sum_{k\ge1}h(kT),\qquad H\equiv\cvel\cdot\bm w=\sum_{k\ge1}\dot h(kT),
\label{eq:GH_sm}
\end{equation}
which is Letter Eq.~(2). In the language of the vibro-impact literature, $G$ is the periodic Green's function of the contact evaluated at zero delay (approached from below)~\cite{Babitsky1998,KemberBabitsky1999}. Both depend on the structure and on $\Omega$, but not on the forcing amplitude, the gap or the restitution coefficient.

\subsection{Impact conditions and their solution}
\emph{Gap closure.} At the impact $\cpos\cdot\bm z^-=\Delta_0$:
\begin{equation}
|D|\cos\psi-JG=\Delta_0,\qquad \psi\equiv\Omega t_i+\chi .
\label{eq:gapclose}
\end{equation}
\emph{Newton's law.} The approach velocity is $\dot\delta^-=\cvel\cdot\bm z^-=V-JH$ with $V=-\Omega|D|\sin\psi$, the approach velocity of the forced motion. Then $J=(1+e)m_*(V-JH)$, or $J[1+(1+e)m_*H]=(1+e)m_*V$. Since $1+(1+e)m_*H=(1+e)\big[\Lambda+\tfrac{1-e}{2(1+e)}\big]=(1+e)\,b$, with $\Lambda=\tfrac12+m_*H$,
\begin{equation}
J=\frac{m_*V}{b}=J_{\rm env}\,j,\qquad J_{\rm env}=\frac{m_*\Omega|D|}{b},\qquad j=-\sin\psi .
\label{eq:J_sm}
\end{equation}
The factor $b$ is positive because $\Lambda\ge0$ (Sec.~\ref{sec:lambda}), so $J>0$ requires $\sin\psi<0$: the forced motion must be approaching at the impact. \emph{Eliminating $\psi$.} Inserting Eq.~\eqref{eq:J_sm} in Eq.~\eqref{eq:gapclose}, $JG=Kj|D|$ with $K=m_*\Omega G/b$, and $\cos\psi=r+Kj$ with $r=\Delta_0/|D|$. Then $\cos^2\psi+\sin^2\psi=1$ gives Letter Eq.~(4),
\begin{equation}
(r+Kj)^2+j^2=1 .
\label{eq:circle_sm}
\end{equation}
$K$ is dimensionless: it compares the displacement that an impulse leaves at the next impact, $JG$, with the forced amplitude $|D|$, per unit of scaled impulse. The impact phase follows from $\cos\psi=r+Kj$, $\sin\psi=-j$, and the impact time is $t_i=(\psi-\chi)/\Omega$ modulo $T$. Section~\ref{sec:law} analyzes the roots.

\subsection{Admissibility}
A candidate orbit is admissible only if the gap stays open between impacts. The trajectory after an impact is known in closed form,
\begin{equation}
\bm z(t_i+\tau)=\bm z_f(t_i+\tau)+e^{\As\tau}\big[\bm z^+-\bm z_f(t_i)\big],\qquad 0<\tau<T .
\end{equation}
We sample the gap function $\cpos\cdot\bm z(t_i+\tau)-\Delta_0$ on a uniform grid of 4000 points per period (1000--2000 in the large studies), refine every grid maximum, and the samples next to both ends of the interval, by bounded maximization of the exact expression, and require the largest value to be below $10^{-9}\max(|D|,\Delta_0)$. Refining the maxima changed the classification of none of the 3846 theory points of the frequency sweeps (\code{s11\_numerical\_checks.py}, part \code{admissible}). Inadmissible solutions are those in which the striker would pass through the pad between impacts; they signal that additional impacts must occur (Sec.~\ref{sec:multi}).

\subsection{Stability}
The deviation from the forced response obeys the homogeneous linear flow between impacts, so a perturbation $\delta\bm z^+$ just after an impact becomes $\Ph\,\delta\bm z^+$ just before the next one. The impact is a linear reset, $\bm z^+=\Rr\bm z^-$ with $\Rr=\I-(1+e)\,m_*\,\bm b\,\cvel^{\top}$, applied on the surface $\cpos\cdot\bm z=\Delta_0$. A perturbed trajectory reaches the surface earlier or later, by $\delta t=-\cpos\cdot\delta\bm z^-/(\cpos\cdot\bm f^-)$, where $\bm f^\pm=\As\bm z^\pm+\bm b_fa(t_i)$ are the vector fields just before and after the impact. Accounting for the different flows during $\delta t$ gives the saltation matrix~\cite{LeineNijmeijer2004,diBernardo2008}
\begin{equation}
\Sa=\Rr+\frac{(\bm f^+-\Rr\bm f^-)\,\cpos^{\top}}{\cpos\cdot\bm f^-},
\end{equation}
so that $\delta\bm z^+=\Sa\,\delta\bm z^-$ to first order. The product $\Sa\Ph$ is the monodromy matrix of the orbit: the linearization of the fixed-time map that advances the state by one forcing period, based at the instant just after an impact. Its eigenvalues are the Floquet multipliers, the same at every base point of the orbit. For a time-periodic system they coincide with the multipliers of the event-to-event (impact) Poincar\'e map defined in the extended phase space $(\bm z,t\bmod T)$, so we use either name. The orbit is asymptotically stable when all multipliers lie inside the unit circle; a real multiplier leaving through $+1$ signals a fold, through $-1$ a period doubling, and a complex pair a Neimark--Sacker bifurcation. Section~\ref{sec:floquet} compares these multipliers with finite-difference multipliers of the full nonlinear model.

\subsection{Harvested power}
The mean power in the load is $P=\langle v^2\rangle/R$, evaluated by the trapezoidal rule on the closed-form trajectory (relative error about $10^{-7}$ with 4001 samples). The input powers of the base forces and the energy lost per impact are computed in the same way; with the dissipation they close the energy balance of the orbit, which is checked in the tests.

\section{The impact-damping number}
\label{sec:lambda}

\paragraph*{Proposition S2.} If the linear structure is passive and asymptotically stable, $\Lambda=\tfrac12+m_*H\ge0$, with equality only if the impulse train dissipates no energy.

\emph{Proof.} Asymptotic stability guarantees that a periodic train of impulses produces a unique periodic steady response (Sec.~\ref{sec:p1}). Remove the base forcing and the restitution law and drive the structure with a prescribed periodic train of impulses of magnitude $J$ acting along $-\M^{-1}\bm g$, as an impact would. In the periodic steady state, $\dot\delta^-=-JH$ and $\dot\delta^+=\dot\delta^--J/m_*$. The work an impulsive generalized force does on a system whose velocity jumps is $J$ times the mean of the velocities before and after, here
\begin{equation}
W=-J\,\frac{\dot\delta^-+\dot\delta^+}{2}=\frac{J^2}{m_*}\Big(\frac12+m_*H\Big)=\frac{J^2\Lambda}{m_*}.
\end{equation}
In steady state the stored energy returns to the same value each period, so $W$ equals the energy dissipated per period by the viscous elements and by the load, which is non-negative. $\square$

\paragraph*{Per-body decomposition.} Because the two bodies interact only through the contact, $H=H_1+H_2$, where $H_i$ is the memory of body $i$'s contribution to $\dot\delta$. With $\Lambda_i=\tfrac12+M_iH_i$ and $m_*/M_1+m_*/M_2=1$,
\begin{equation}
\Lambda=\frac{m_*}{M_1}\Lambda_1+\frac{m_*}{M_2}\Lambda_2,\qquad \Lambda_i\ge0 ,
\label{eq:Lambda_split}
\end{equation}
where $\Lambda_i\ge0$ follows from Proposition~S2 applied to each body alone. The receiver number $\Lambda_2$ reappears in the energy identity of Sec.~\ref{sec:energy}.

\paragraph*{Interpretation.} $\Lambda=m_*W/J^2$ is the energy that the structure absorbs between impacts, per impulse squared and in units of the effective mass. Through $b$ it caps the envelope, $J_{\rm env}\le m_*\Omega|D|/\Lambda$. Dissipation also enters the impulse through $G$ and $D$, which damping changes, so $\Lambda$ is not its only route. In the undamped limit $H\to-1/(2m_*)$ and $\Lambda\to0$ (Sec.~\ref{sec:resonances}). Numerically, $\min\Lambda=4\times10^{-3}$ over 0.8--6~Hz for the three baseline variants, and $\Lambda\in[0.002,9.8]$ over the random designs of Sec.~\ref{sec:generality}.

\section{Structure of the impulse and the restitution law}
\label{sec:law}

\subsection{Geometry and branches}
Equation~\eqref{eq:circle_sm} states that the point $(\cos\psi,\,j)=(r+Kj,\,j)$ lies on the unit circle. As $j$ varies, $(r+Kj,j)$ traces the straight line through $(r,0)$ with inverse slope $K$. A root with $J>0$ is an intersection of that line with the upper half of the circle, and $j$ is its height (Letter Fig.~3a). Solving the quadratic $(1+K^2)j^2+2rKj+r^2-1=0$,
\begin{equation}
j_\pm=\Phi_\pm(K;r)=\frac{-Kr\pm\sqrt{1+K^2-r^2}}{1+K^2}.
\label{eq:Phi_sm}
\end{equation}
The cases follow from the position of $(r,0)$ relative to the circle.
\begin{itemize}
\item $r<1$ (the point is inside): the line always meets the upper half circle exactly once; $j_+>0>j_-$.
\item $r>1$ (outside): real roots require $1+K^2\ge r^2$. Both are positive if and only if $K\le-\sqrt{r^2-1}$; for $K\ge\sqrt{r^2-1}$ both are negative. The roots merge at $1+K^2=r^2$, where the line is tangent to the circle and $j_+=j_-=|K|/r>0$. This is an algebraic fold: two roots with nonzero impulse coalesce, which is not grazing. It is a saddle-node bifurcation of physical orbits when both orbits are admissible near the fold and the fold is nondegenerate, i.e., the discriminant $1+K^2-r^2$ crosses zero transversally as a parameter varies; an algebraic fold of inadmissible roots is not a bifurcation of the dynamics. For $|K|<\sqrt{r^2-1}$ no impacting period-one orbit exists.
\item $r=1$ (on the circle): one root is $j=0$, an impact with zero velocity, i.e., grazing of the impact-free motion with the stop.
\end{itemize}
The end of the period-one branch of the removed variant at 3.31~Hz ($A=0.1$~m/s$^2$, $r=1.10$, $K=-0.46$) is such a fold, at which $j=0.42$; near it both orbits are admissible, the upper one stable and the lower one unstable, as for a saddle-node. In the frequency sweeps of Sec.~\ref{sec:energy}, every one of the 2573 stable admissible orbits lies on the upper branch, and all 992 lower-branch orbits are unstable (all are admissible).

\paragraph*{Proposition S4 (saturation).} On both branches $J\le J_{\rm env}$. Equality holds if and only if the orbit lies on the upper branch and $K=-r$, i.e.,
\begin{equation}
G=-\frac{\Delta_0}{J_{\rm env}} .
\label{eq:sat}
\end{equation}
For $r>1$ the lower branch at $K=-r$ has $j_-=(r^2-1)/(r^2+1)<1$.

\emph{Proof.} $j=-\sin\psi\le1$, with equality only for $\psi=-\pi/2$; then $\cos\psi=0=r+Kj=r+K$. Conversely, at $K=-r$ the square root in Eq.~\eqref{eq:Phi_sm} equals one, so $\Phi_+=(r^2+1)/(1+r^2)=1$ and $\Phi_-=(r^2-1)/(r^2+1)$, which is positive only for $r>1$ and then smaller than one. Algebraically, $\Phi_+\le1$ is the Cauchy--Schwarz inequality $(-K)r+1\cdot\sqrt{1+K^2-r^2}\le\sqrt{K^2+1}\,\sqrt{r^2+1+K^2-r^2}$. $\square$

\paragraph*{Saturation and the backbone.} At saturation $\cos\psi=0$, so the gap condition~\eqref{eq:gapclose} reduces to $-J_{\rm env}G=\Delta_0$, which is Eq.~\eqref{eq:sat}. Physically, the forced contact displacement vanishes at the instant of impact, the forced approach velocity is maximal, and the displacement memory of the earlier impulses alone closes the gap. Without forcing and dissipation ($D=0$, $e=1$, no damping, short- or open-circuited load), a free periodic impacting motion with impulse $J$ must satisfy $G_0(\Omega)=-\Delta_0/J$: the backbone (skeleton) curve of free vibro-impact motion of the pair~\cite{Babitsky1998,BabitskyKrupenin2001}, provided that this free motion is admissible, i.e., that the gap stays open between impacts. Equation~\eqref{eq:sat} has the same algebraic structure, with the damped compliance $G$ in place of $G_0$ and the envelope in place of the free impulse. The two conditions define different curves: $G\to G_0$ only as all dissipation vanishes, and not uniformly near the poles (Sec.~\ref{sec:poles}). Saturation therefore lies on the damped counterpart of the backbone and approaches the conservative backbone in the weak-damping limit, away from poles; satisfying either relation does not by itself guarantee an admissible orbit. Table~\ref{tab:backbone} quantifies the difference in the device. The conservative backbone point with the saturated impulse lies 0.3--2.0\% below the saturation frequency, although $G$ and $G_0$ differ there by 30--140\%: both vary steeply with $\Omega$, so a large difference in compliance maps to a small difference in frequency. At zero clearance both conditions reduce to the zeros of the respective compliance.

\begin{table}[!htbp]
\caption{Saturation against the conservative backbone (\code{s12\_fold\_and\_conversion.py}): saturation frequency $f_{\rm sat}$ ($K=-r$), damped $G$ and undamped short-circuit $G_0$ there (s/kg), frequency $f_{\rm b}$ at which $G_0=-\Delta_0/J_{\rm env}(f_{\rm sat})$ in the same pole interval, their relative offset, and $\Lambda$ at saturation.}
\label{tab:backbone}
\begin{ruledtabular}
\begin{tabular}{lcccccc}
Variant, forcing & $f_{\rm sat}$ (Hz) & $G$ & $G_0$ & $f_{\rm b}$ (Hz) & $(f_{\rm b}-f_{\rm sat})/f_{\rm sat}$ & $\Lambda$ \\
\hline
frozen, $A=0.1$ m/s$^2$ & 2.0880 & $-0.391$ & $-0.273$ & 2.0821 & $-0.28\%$ & 0.206 \\
frozen, $A=0.3$ m/s$^2$ & 2.1019 & $-0.125$ & $+0.007$ & 2.0953 & $-0.31\%$ & 0.190 \\
removed, $A=0.1$ m/s$^2$ & 3.2272 & $-0.851$ & $-0.508$ & 3.1748 & $-1.62\%$ & 0.066 \\
removed, $A=0.3$ m/s$^2$ & 3.3235 & $-0.312$ & $+0.119$ & 3.2575 & $-1.99\%$ & 0.076 \\
\end{tabular}
\end{ruledtabular}
\end{table}

\paragraph*{Envelope saturation, compliance zeros and impulse maxima.} Four conditions must be distinguished: the zeros of the conservative compliance $G_0$, the zeros of the damped $G$, saturation ($K=-r$), and the maxima of $J(\Omega)$. Saturation coincides with the zero of $G$ only for $rb\to0$, i.e., small gaps or nearly elastic, undamped impacts. Because $J_{\rm env}$ varies with $\Omega$, the impulse maximum need not coincide with saturation either; it lies where $\Phi$ is close to one. Table~\ref{tab:env} lists the four locations for frequency sweeps of the exact damped theory, together with the validity of the orbit at the maximum. At large forcing (small $r$) the upper-branch orbit near saturation can be inadmissible: for the frozen variant at $A=1$~m/s$^2$ the gap function between impacts reaches $+6\Delta_0$ at 2.10~Hz, and the largest stable admissible impulse lies on the admissibility boundary at 2.19~Hz, where $\Phi=0.56$.

\begin{table}[!htbp]
\caption{Impulse maxima of the upper-branch period-one impulse against saturation and compliance zeros (frequencies in Hz): maximum of $J$ over all upper-branch orbits, saturation point $K=-r$, zero of the damped $G$, zero of $G_0$ with short-circuit modes, $K$ and $r$ at the maximum, $\Phi=J/J_{\rm env}$ there, and whether the orbit at the maximum is admissible and stable.}
\label{tab:env}
\begin{ruledtabular}
\begin{tabular}{lccccccc}
Variant, forcing & $J_{\max}$ & $K=-r$ & damped $G=0$ & $G_0=0$ & $K$, $r$ at $J_{\max}$ & $\Phi$ & valid \\
\hline
frozen, $A=0.1$ m/s$^2$ & 2.1058 & 2.0878 & 2.1084 & 2.1015 & $-0.034$, 0.251 & 0.976 & yes \\
frozen, $A=1$ m/s$^2$ & 2.1206 & 2.1066 & 2.1084 & 2.1015 & $0.171$, 0.026 & 0.981 & no (inadmissible) \\
removed, $A=1$ m/s$^2$ & 3.3367 & 3.3622 & 3.3803 & 3.3055 & $-0.280$, 0.111 & 0.986 & yes \\
removed, $A=10$ m/s$^2$ & 3.3518 & 3.3780 & 3.3803 & 3.3055 & $-0.181$, 0.011 & 0.986 & yes \\
free, $A=0.3$ m/s$^2$ & 1.7737 & 1.9200 & 1.8356 & 1.8085 & $-0.570$, 0.062 & 0.894 & no (inadmissible) \\
\end{tabular}
\end{ruledtabular}
\end{table}

\subsection{Limits}
\emph{At a zero of $G$}, $K=0$ and $j_+=\sqrt{1-r^2}$: the gap condition no longer involves $J$, and the impulse $J_{\rm env}\sqrt{1-r^2}$ is set by restitution and dissipation. \emph{Away from saturation}, for $|K|\gg1$ and away from folds, $|K|\Phi_+=(1\mp r)[1-(1\mp r)/(2K^2)]+O(K^{-4})$ for $K\gtrless0$, so $J\to(|D|\mp\Delta_0)/|G|$: the impulse is fixed by the forced amplitude, the gap and the compliance, and does not depend on $e$ or $\Lambda$.

\subsection{Restitution law and elasticity}
$G$, $D$, $\Delta_0$ and $\Lambda$ do not depend on $e$. Restitution enters only through $b(e)=\Lambda+(1-e)/[2(1+e)]$, and both $J_{\rm env}$ and $K$ are proportional to $1/b$. For two coefficients, $\gamma=b(e_2)/b(e_1)$ multiplies both, and exactly
\begin{equation}
\frac{J_\pm(e_1)}{J_\pm(e_2)}=\gamma\,\frac{\Phi_\pm(\gamma K;r)}{\Phi_\pm(K;r)},\qquad K=K(e_2),\qquad
\gamma=\frac{\Lambda+\frac{1-e_2}{2(1+e_2)}}{\Lambda+\frac{1-e_1}{2(1+e_1)}} .
\label{eq:ratio}
\end{equation}
In the undamped limit $\gamma(0)=(1+e_1)(1-e_2)/[(1+e_2)(1-e_1)]$, which is 13 for $e_1=0.95$ and $e_2=0.5$; $\gamma\to1$ as $\Lambda\to\infty$.

\paragraph*{Proposition S5 (restitution sensitivity).} With $S=\sqrt{1+K^2-r^2}>0$ and $\epsilon=(1-e)/[2(1+e)]$, so that $b=\Lambda+\epsilon$,
\begin{equation}
\mathcal{E}_\pm\equiv\frac{\partial\ln J_\pm}{\partial\ln b^{-1}}=\pm\frac{\Phi_\pm(K;r)}{S},\qquad
\frac{\partial\ln J_\pm}{\partial\ln\epsilon}=-\mathcal{E}_\pm\,\frac{\epsilon}{b},\qquad
\frac{\partial\ln J_\pm}{\partial e}=\frac{\mathcal{E}_\pm}{(1+e)^2\,b}.
\label{eq:elast}
\end{equation}
\emph{Proof.} Since $J_{\rm env}\propto b^{-1}$ and $K\propto b^{-1}$, $\partial\ln J/\partial\ln b^{-1}=1+K\,\partial_K\ln\Phi$. For the upper branch, with $N=S-Kr$, $\Phi=N/(1+K^2)$ and $\partial_KN=-r+K/S$,
\[
1+K\frac{\partial_K\Phi}{\Phi}=\frac{1-K^2}{1+K^2}+\frac{K(K-rS)}{S(S-Kr)} .
\]
Multiplying by $(1+K^2)S(S-Kr)$, the right-hand side becomes $(1-K^2)S^2+(1+K^2)K^2-2KrS$, which equals $(S-Kr)^2$ because $S^2=1+K^2-r^2$. Hence $1+K\partial_K\ln\Phi_+=\Phi_+/S$. The lower branch follows with $S\to-S$. Finally, $\partial\ln b^{-1}/\partial\ln\epsilon=-\epsilon/b$ and $d\epsilon/de=-1/(1+e)^2$. $\square$

\paragraph*{Geometric and dissipative sensitivity.} Equation~\eqref{eq:elast} separates the response of the impulse to restitution into two mechanisms. The \emph{geometric factor} $\mathcal{E}_\pm$ (the normalized elasticity) depends only on $K$, $r$ and the branch (Letter Fig.~3b). The upper branch grows with $e$ and the lower branch falls. $\mathcal{E}_+$ equals 1 at $K=0$ and at saturation ($K=-r$, where $S=1$ and $\Phi_+=1$). For $0<r<1$ its maximum over $K$ is not at saturation: it lies between saturation and the zero of $G$, $-r<K<0$, with values 1.07, 1.39 and 1.75 at $r=0.5$, 0.9 and 0.99, and it tends to 2 as $r\to1$, $K\to0^-$. It diverges at folds ($S\to0$), and for $|K|\gg1$ away from folds it is $(1\mp r)/K^2+O(K^{-4})$. The \emph{dissipative factor} $\epsilon/b\in[0,1]$ is the share of restitution in the total impact damping $b=\Lambda+\epsilon$; equivalently, $1/[(1+e)^2b]$ converts $\mathcal{E}_\pm$ into the physical sensitivity $\partial\ln J/\partial e$. It is small whenever the structural and electrical losses captured by $\Lambda$ dominate the restitution loss. For example, $K=0$, $\Lambda=10$ and $e=0.8$ give $\mathcal{E}_+=1$ but $\partial\ln J/\partial e=0.031$: the impulse is nearly insensitive to restitution although the displacement memory vanishes. Over the random designs of Sec.~\ref{sec:generality}, $\Lambda\in[0.002,9.8]$ and $e\in[0.5,0.95]$ allow $\epsilon/b$ from about $10^{-3}$ to 0.99. A weak dependence on restitution therefore indicates $|K|\gg1$ or $\Lambda\gg\epsilon$, not large $|K|$ alone; a strong dependence requires $|K|\lesssim1$ or a nearby fold, together with $\epsilon\gtrsim\Lambda$.

\subsection{Checks}
The law is algebra on the closed form, so numerical checks guard the implementation. On 400 random (design, variant, frequency) samples with $\Lambda\in[0.002,9.8]$ and $r\in[0.001,1.4]$, the ratio law agrees with the period-one solver to $3\times10^{-13}$ (\code{s8c\_restitution\_law.py}). The elasticity~\eqref{eq:elast} agrees with central finite differences of the solver ($\Delta e=10^{-6}$) to $2\times10^{-8}$ on 25 cases covering both branches (\code{tests/test\_structure.py}). The physical test is the comparison with simulations of the full model, Letter Fig.~3(c) and Table~\ref{tab:restitution}. For these cases, at $e=0.8$, the geometric factor and the dissipative share are $\mathcal{E}_+=1.06$ and $\epsilon/b=0.23$ (frozen, 2.105~Hz), 1.22 and 0.45 (removed, 3.25~Hz; 4.4 and 0.76 at $e=0.4$, where the orbit is 0.01 from the fold in $1+K^2-r^2$), and 0.02--0.04 and 0.16--0.21 off resonance.

\begin{table}[!htbp]
\caption{Harvested power ($\mu$W) against restitution in full simulations, with the closed form in brackets. ``--'' means no stable admissible period-one orbit. At $e=0.3$ in the removed case the impacting orbit has disappeared beyond the fold and the motion becomes non-impacting.}
\label{tab:restitution}
\small
\begin{ruledtabular}
\begin{tabular}{lllll}
$e$ & frozen, 2.105 Hz ($A=0.03$) & frozen, 2.6 Hz & removed, 3.25 Hz & removed, 2.6 Hz \\
& $|K|=0.023$--$0.053$, $r=0.84$ & $|K|=4.7$--$8.7$ & $|K|=0.39$--$1.35$, $r=1.07$ & $|K|=3.1$--$6.7$ \\
\hline
0.3 & 4.78 (4.80) & 4.48 (4.49) & 0.58 (--) & 2.85 (2.85) \\
0.5 & 6.25 (6.28) & 4.52 (4.53) & 1.31 (1.34) & 2.96 (2.96) \\
0.8 & 10.1 (10.1) & 4.56 (4.56) & 20.6 (20.8) & 3.06 (3.06) \\
0.95 & 13.3 (13.5) & 4.74 (--) & 52.7 (52.6) & 3.09 (3.09) \\
\end{tabular}
\end{ruledtabular}
\end{table}

\subsection{Fold-induced amplification}
\label{sec:fold}
Near the fold of the removed variant (3.25~Hz, $A=0.1$~m/s$^2$) the power grows 216-fold in the closed form between $e=0.4$ and 0.95 (224-fold in simulation). The power identity of Sec.~\ref{sec:energy}, $P=P_f-2JB+J^2C$, separates the contributions (Table~\ref{tab:fold}, Letter Fig.~3d; \code{s12\_fold\_and\_conversion.py}). $P_f=0.578$~$\mu$W and $C$ do not depend on $e$.
\begin{enumerate}
\item \emph{Impulse.} $J$ grows 7.5-fold. Both factors of Eq.~\eqref{eq:elast} are large at small $e$: $\mathcal{E}_+=4.4$ at $e=0.4$, because the orbit is 0.010 from the fold in $1+K^2-r^2$, and $\epsilon/b=0.76$, because $\Lambda=0.068$ is small. As $e$ grows, the orbit moves away from the fold, through saturation near $e=0.9$ ($j=0.996$), and both factors decrease.
\item \emph{Impulse-train power.} $J^2C$ grows by $7.5^2=56$.
\item \emph{Interference.} The remaining factor of 3.8 comes from $-2JB$. The impact phase moves from $-27^\circ$ to $-104^\circ$, through the instant of fastest forced approach, and $B$ changes sign: $-2JB$ goes from $-1.22$ to $+1.88$~$\mu$W. At $e=0.4$ destructive interference makes $P=0.24$~$\mu$W smaller than the impact-free power: the impacting orbit harvests less than the coexisting impact-free motion would.
\end{enumerate}
The large ratio therefore combines a singular impulse sensitivity, a small reference power reduced by destructive interference, and a change of impact phase. Below $e\approx0.38$ the impacting orbit is lost at the fold, and the simulation settles on the impact-free motion ($P=P_f$).

\begin{table}[!htbp]
\caption{Removed variant near its fold (3.25~Hz, $A=0.1$~m/s$^2$): impulse, scaled impulse, impact phase, distance from the fold, geometric factor and dissipative share of the restitution sensitivity, and the terms of $P=P_f-2JB+J^2C$ ($P_f=0.578$~$\mu$W at every $e$), with the simulated power of the full model in the last column. Powers in $\mu$W.}
\label{tab:fold}
\small
\begin{ruledtabular}
\begin{tabular}{lcccccccccc}
$e$ & $J$ (mN\,s) & $j$ & $\psi$ ($^\circ$) & $1+K^2-r^2$ & $\mathcal{E}_+$ & $\epsilon/b$ & $-2JB$ & $J^2C$ & $P$ & $P$ (sim.) \\
\hline
0.40 & 0.227 & 0.449 & $-27$ & 0.010 & 4.39 & 0.76 & $-1.22$ & 0.89 & 0.24 & 0.23 \\
0.50 & 0.387 & 0.638 & $-40$ & 0.078 & 2.29 & 0.71 & $-1.83$ & 2.59 & 1.34 & 1.31 \\
0.60 & 0.575 & 0.781 & $-51$ & 0.182 & 1.83 & 0.65 & $-2.26$ & 5.73 & 4.05 & 3.99 \\
0.70 & 0.818 & 0.899 & $-64$ & 0.351 & 1.52 & 0.56 & $-2.35$ & 11.58 & 9.81 & 9.67 \\
0.80 & 1.126 & 0.980 & $-78$ & 0.643 & 1.22 & 0.45 & $-1.69$ & 21.95 & 20.83 & 20.58 \\
0.90 & 1.499 & 0.996 & $-95$ & 1.202 & 0.91 & 0.28 & $+0.27$ & 38.86 & 39.71 & 39.53 \\
0.95 & 1.702 & 0.970 & $-104$ & 1.684 & 0.75 & 0.16 & $+1.88$ & 50.11 & 52.56 & 52.73 \\
\end{tabular}
\end{ruledtabular}
\end{table}

\section{Energy received by the struck body and harvested power}
\label{sec:energy}

\subsection{Energy received per impact}
Let $w$ be the receiver's contact velocity along $+x$ (here $w=\dot x$). Its value just before an impact is the impact-free part plus the memory of the receiver's own response to the impulse train, $w^-=w_f(t_i)-JH_2$, where $H_2$ is the receiver component of the memory vector $\bm w$ of Eq.~\eqref{eq:w}. Inserting this in Eq.~\eqref{eq:dK},
\begin{equation}
\Delta E_2=-Jw_f(t_i)+\frac{J^2}{M_2}\Lambda_2,\qquad \Lambda_2=\tfrac12+M_2H_2\ge0 ,
\label{eq:dE2}
\end{equation}
which is Letter Eq.~(6). The first term is the interaction of the impulse with the directly forced motion of the receiver; the second is the energy absorbed through the periodic impulse train, non-negative by Proposition~S2 applied to the receiver. If the receiver is not forced directly ($w_f=0$), $\Delta E_2\propto J^2$ and, at fixed frequency, the restitution ratio of the received energy is the square of the impulse ratio~\eqref{eq:ratio}. In the device the base drives the receiver directly, and $\Delta E_2$ is negative over part of the band (for the frozen variant at $A=0.1$~m/s$^2$, on 188 of the 641 frequencies with a valid orbit): there the impacts take energy from the receiver.

\subsection{Harvested power}
Between impacts the voltage is the impact-free voltage plus the response to the impulse train. Over one period starting at $t_i$,
\begin{equation}
v(t_i+\tau)=v_f(t_i+\tau)-J\,u(\tau),\qquad u(\tau)=\bm c_v\cdot e^{\As\tau}(\I-\Ph)^{-1}\bm b,\qquad 0<\tau<T,
\end{equation}
where $\bm c_v$ extracts the voltage from the state. Squaring and averaging,
\begin{equation}
P=P_f-2JB+J^2C,\qquad P_f=\frac{\langle v_f^2\rangle}{R},\quad B=\frac{\langle v_fu\rangle}{R},\quad C=\frac{\langle u^2\rangle}{R}\ge0 .
\label{eq:Pdec}
\end{equation}
$P_f$ is the impact-free power, $C$ the power of a unit periodic impulse train (a property of the structure and of $\Omega$), and $B$ the overlap of the forced and impact-induced voltages, which depends on the impact phase. Because $B$ can be positive, $P$ is not monotonic in $J$: for $0<J<2B/C$ the impacts deliver less power than the impact-free motion, and a larger impulse (for instance, from a larger $e$) can lower the power.

\subsection{Conversion of absorbed energy}
\label{sec:conversion}
\paragraph*{Proposition S6 (conversion bound).} Let the receiver be passive and asymptotically stable, and let it interact with the striker only through the contact. Then
\begin{equation}
0\le CT\le\frac{\Lambda_2}{M_2},\qquad\text{i.e.,}\qquad
J^2C=\eta_{\rm imp}\,\frac{\Lambda_2}{M_2T}\,J^2,\qquad
\eta_{\rm imp}=\frac{M_2TC}{\Lambda_2}\in[0,1],
\label{eq:conv}
\end{equation}
with $\eta_{\rm imp}=1$ if and only if the receiver has no mechanical dissipation.

\emph{Proof.} Remove the base forcing and drive the coupled system with the periodic impulse train alone. Because the bodies are coupled only through the contact, the receiver's part of the response is its response to its own share of the impulses, $-J\M_2^{-1}\bm g_2$ per period, and the load voltage is $-Ju(\tau)$. Proposition~S2 applied to the receiver gives the work done on it per period, $J^2\Lambda_2/M_2$. In the periodic steady state this work equals the energy dissipated in the receiver per period: the mechanical part, which is non-negative, plus the electrical part $J^2CT$. Hence $J^2CT\le J^2\Lambda_2/M_2$, with equality only without mechanical damping. $\square$

With $J=J_{\rm env}j$ this gives Letter Eq.~(6),
\begin{equation}
P_{\rm imp}\equiv J^2C=\eta_{\rm imp}\,\frac{\Lambda_2}{M_2T}\,J_{\rm env}^2\,j^2 ,
\end{equation}
which separates the impulse-induced power into impulse saturation ($J_{\rm env}j$), absorption by the receiver ($\Lambda_2/M_2$, per unit impulse squared and per period) and electrical conversion ($\eta_{\rm imp}$). $\eta_{\rm imp}$ depends only on the receiver and on $\Omega$, not on the striker, the gap or the restitution. The factorization concerns the impulse-induced term; the forced terms $P_f-2JB$ of Eq.~\eqref{eq:Pdec} are not bounded by it, and the interference term can have either sign. Maximizing the impulse alone therefore maximizes neither the absorbed energy, which also depends on $\Lambda_2/M_2$, nor the useful power.

\begin{figure}[!htbp]
\includegraphics[width=0.8\textwidth]{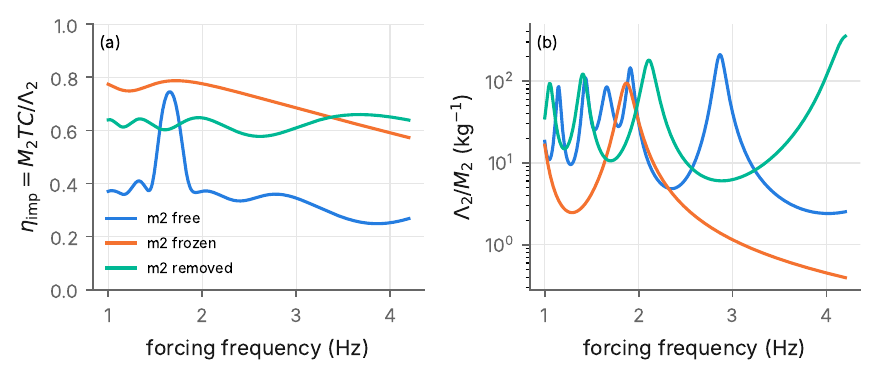}
\caption{(a)~Conversion factor $\eta_{\rm imp}=M_2TC/\Lambda_2$ of Proposition~S6 for the three variants. (b)~Energy absorbed by the receiver per period and per unit impulse squared, $\Lambda_2/M_2$.}
\label{fig:conv}
\end{figure}

\paragraph*{Values for the device.} Over 1.0--4.2~Hz (Fig.~\ref{fig:conv}), $\eta_{\rm imp}$ lies in 0.57--0.79 (median 0.72) for the frozen variant, 0.58--0.66 (median 0.63) for the removed variant and 0.25--0.75 (median 0.35) for the free variant. In the free variant a large part of the absorbed energy is dissipated by the pivot damping of the internal pendulum: without it, the median rises to 0.52; the remaining difference comes from modes in which the beam, and hence the transducer, moves little. Tests check $0\le\eta_{\rm imp}\le1$ on all three variants and $\eta_{\rm imp}=1$ to $10^{-6}$ for receivers without mechanical damping (\code{tests/test\_structure.py}).

\subsection{Checks and the location of the maxima}
On every orbit of the frequency sweeps (three variants, $A=0.1$ and 0.3~m/s$^2$, 1.0--4.2~Hz in steps of 2.5~mHz), Eqs.~\eqref{eq:dE2} and \eqref{eq:Pdec} agree with the directly computed energy gain and power to $6\times10^{-11}$ and $4\times10^{-13}$ (\code{s9\_energy\_power.py}). For the 99 simulations re-run to record impulses (all runs classified period-one in the sweep), the closed form predicts the impulse with a median error of 0.08\% and at most 2.5\% for the strain-valid runs, and the received energy per impact with a median error of 0.12\% and at most 15\% (a difference of kinetic energies, which amplifies small errors). Table~\ref{tab:maxima} compares the locations of saturation and of the maxima of $J$, $\Delta E_2$ and $P$ along the valid branch. They are close but distinct: impulse, received energy and harvested power are different objectives.

\begin{table}[!htbp]
\caption{Saturation point and maxima (Hz) of the impulse, of the energy received per impact and of the load power along the stable admissible period-one branch.}
\label{tab:maxima}
\begin{ruledtabular}
\begin{tabular}{lcccc}
Variant, forcing & $K=-r$ & $J_{\max}$ & $(\Delta E_2)_{\max}$ & $P_{\max}$ \\
\hline
frozen, $A=0.1$ m/s$^2$ & 2.0875 & 2.1050 & 2.1275 & 2.1125 \\
frozen, $A=0.3$ m/s$^2$ & 2.1000 & 2.1275 & 2.1400 & 2.1275 \\
removed, $A=0.1$ m/s$^2$ & 3.2250 & 3.2100 & 3.1700 & 3.2100 \\
removed, $A=0.3$ m/s$^2$ & 3.3225 & 3.3000 & 3.2700 & 3.3025 \\
\end{tabular}
\end{ruledtabular}
\end{table}

\section{Impact resonances: the conservative skeleton and its damped form}
\label{sec:resonances}

\subsection{Modal form of the impact compliance}
Consider the mechanical structure with the load short-circuited ($v=0$) and proportional damping. Let $\bm\phi_j$ be its modes, normalized so that $\bm\phi_j^\top\M\bm\phi_k=\delta_{jk}$, with frequencies $\omega_j$ and damping ratios $\zeta_j$. The initial velocity $\M^{-1}\bm g$ excites mode $j$ with modal velocity $\bm g^\top\bm\phi_j$, so
\begin{equation}
h(t)=\sum_jp_j\,e^{-\zeta_j\omega_jt}\frac{\sin\omega_{dj}t}{\omega_{dj}},\qquad p_j=(\bm g^\top\bm\phi_j)^2,\qquad \omega_{dj}=\omega_j\sqrt{1-\zeta_j^2}.
\end{equation}
Completeness, $\sum_j\bm\phi_j\bm\phi_j^\top=\M^{-1}$, gives $\sum_jp_j=1/m_*$. With $q_j=e^{(-\zeta_j\omega_j+i\omega_{dj})T}$,
\begin{equation}
G=\sum_j\frac{p_j}{\omega_{dj}}\,\mathrm{Im}\frac{q_j}{1-q_j},\qquad
H=\sum_jp_j\,\mathrm{Re}\Big[\Big(1+\frac{i\zeta_j}{\sqrt{1-\zeta_j^2}}\Big)\frac{q_j}{1-q_j}\Big].
\label{eq:GHmodal}
\end{equation}

\subsection{The undamped limit}
As $\zeta_j\to0$, $q_j\to e^{i\theta_j}$ with $\theta_j=2\pi\omega_j/\Omega$, and the identity $e^{i\theta}/(1-e^{i\theta})=-\tfrac12+\tfrac i2\cot(\theta/2)$ gives Letter Eq.~(7),
\begin{equation}
G\to G_0(\Omega)=\sum_j\frac{p_j}{2\omega_j}\cot\frac{\pi\omega_j}{\Omega},\qquad H\to-\frac{1}{2m_*},\qquad \Lambda\to0 .
\label{eq:G0_sm}
\end{equation}
This Abel limit is the limit of the convergent damped sums, but the limit is not uniform near the poles (Sec.~\ref{sec:poles}).

\subsection{Proposition S3 (interlacing)}
Let the structure be conservative (undamped, with any fixed load that adds no dissipation, e.g., short or open circuit), and keep in Eq.~\eqref{eq:G0_sm} only the contact-active modes, $p_j>0$; modes with $p_j=0$ contribute neither terms nor poles. Then
\begin{equation}
\frac{dG_0}{d\Omega}=\frac{\pi}{2\Omega^2}\sum_jp_j\csc^2\frac{\pi\omega_j}{\Omega}>0
\end{equation}
wherever $G_0$ is defined. At each point of the pole set $\{\omega_j/n\}$, $n=1,2,\dots$, the terms whose pole it is jump from $+\infty$ to $-\infty$; if several modes share the point (coincident poles), they jump together, so the argument is unchanged. Hence, on each open interval between consecutive pole points, $G_0$ is continuous and strictly increasing from $-\infty$ to $+\infty$, and has exactly one zero. Above the highest pole $G_0$ rises from $-\infty$ and is positive for large $\Omega$, so there is one more zero. $\square$

The positive derivative is the analog of Foster's reactance theorem for lossless one-ports~\cite{Foster1924}: collocation of excitation and observation (both at the contact, through $\bm g$) makes every residue $p_j$ positive, as in a driving-point reactance. For a non-collocated pair of points the residues could have either sign and the zeros need not interlace. The theorem concerns the conservative system. The dissipative electromechanical system has a damped $G$ whose zeros it describes only approximately (Sec.~\ref{sec:poles}).

\paragraph*{Meaning of the zeros.} At a zero of $G$ the free responses to all earlier impulses add up to no relative displacement at the instant of impact; for $\Delta_0=0$ this is the condition for free periodic impacting motion (Sec.~\ref{sec:law}), so the zeros of $G_0$ are the backbone frequencies at zero clearance. For a single oscillator striking a rigid stop, $G_0=(p_1/2\omega_1)\cot(\pi\omega_1/\Omega)$, with zeros $\Omega=2\omega_1/(2n+1)$ and poles $\omega_1/n$; together they form the set $\omega_1/\Omega=n/2$ of the classical resonances of period-one motion of the impact oscillator~\cite{Ivanov1993,GoodmanSimpson2026}.

\paragraph*{Relation to the literature.} The periodic Green's function of a linear system, its modal expansion, its use to construct exact periodic vibro-impact motions, the representation of periodic vibro-impact processes by the impulse and phase of the impacts, and the backbone curves and resonances of vibro-impact systems with lumped and distributed parameters are classical~\cite{Babitsky1998,BabitskyKrupenin1985,BabitskyKrupenin2001,BabitskiiVeprikKrupenin1988,KemberBabitsky1999,Krupenin2010}. The two conditions of Sec.~\ref{sec:p1}, gap closure and the impact law written in $(J,\psi)$, are an instance of that impulse--phase representation. We could not access every part of these works, including Ref.~\cite{Krupenin2010}; the elimination of the phase that leads to Eq.~\eqref{eq:circle_sm}, and the monotonicity of $G_0$ between its poles, a direct consequence of the cotangent series, may be stated there. We therefore do not claim the line--circle form itself as new. The contributions claimed are its consequences: the normalization to the two invariants $K$ and $r$ with the universal saturation bound and its branch structure (Proposition~S4); the passivity of $\Lambda$ (Proposition~S2) and the resulting conversion bound (Proposition~S6); the separation of the restitution sensitivity into geometric and dissipative factors (Proposition~S5); the energy and power identities and their use to explain fold-induced amplification (Sec.~\ref{sec:fold}); the statement of interlacing for multimode contacts with its limits; and the distinction, measured over random designs, between spectral and realizable impact resonances (Sec.~\ref{sec:generality}).

\subsection{Damped compliance near the poles; primary and subharmonic poles}
\label{sec:poles}
Write $\theta_j=\omega_{dj}T=2\pi n+\epsilon$ near the pole $\Omega=\omega_{dj}/n$, and $\rho_j=e^{-\zeta_j\omega_jT}=1-\delta_j$, $\delta_j\approx2\pi n\zeta_j$. Then
\begin{equation}
\mathrm{Im}\frac{q_j}{1-q_j}=\frac{\rho_j\sin\epsilon}{1-2\rho_j\cos\epsilon+\rho_j^2},\qquad
\mathrm{Re}\frac{q_j}{1-q_j}=\frac{\rho_j\cos\epsilon-\rho_j^2}{1-2\rho_j\cos\epsilon+\rho_j^2}.
\end{equation}
Three consequences follow, each checked numerically in Table~\ref{tab:poles}.
\begin{enumerate}
\item \emph{The resonant mode leaves no displacement memory at the pole.} At $\epsilon=0$ its contribution to $G$ vanishes. On either side it reaches $\pm p_j/(4\pi n\zeta_j\omega_j)$ at $\epsilon=\pm\delta_j$, i.e., at $\Omega\approx(\omega_j/n)(1\mp\zeta_j)$, and in between it decreases. The damped $G$ therefore crosses zero with negative slope near each pole whose extrema exceed the contribution of the other modes. Such zeros are not impact resonances in the sense of Proposition~S3.
\item \emph{Its velocity memory is large there.} At $\epsilon=0$, $\mathrm{Re}\,q_j/(1-q_j)=\rho_j/(1-\rho_j)\approx1/(2\pi n\zeta_j)$, so $\Lambda$ rises by about $m_*p_j/(2\pi n\zeta_j)$: 2.7--21 for the baseline. With $b\approx\Lambda$, $J_{\rm env}$ falls accordingly, and near-pole zeros of the damped $G$ are unfavorable.
\item \emph{Primary and subharmonic poles differ.} At a subharmonic pole ($n\ge2$) the forced amplitude $|D|$ stays finite, $K\approx0$ and $J\approx J_{\rm env}\sqrt{1-r^2}\propto\zeta_j$: the impulse vanishes with the damping (in the undamped limit, $J\approx(|D|\mp\Delta_0)/|G_0|\to0$). At a primary resonance ($n=1$) the forced amplitude also diverges, $|D|\approx|\bm g^{\top}\bm\phi_j||f_j|/(2\zeta_j\omega_j^2)$ with $f_j=\bm\phi_j^{\top}\bm s\,A$, and the two divergences cancel:
\begin{equation}
J_{\rm env}\to J_{\rm res}=\frac{\pi|f_j|}{\omega_j\,|\bm g^{\top}\bm\phi_j|}=\frac{|f_j|\,T/2}{|\bm g^{\top}\bm\phi_j|}\quad(\zeta_j\to0).
\label{eq:Jres}
\end{equation}
Near the pole $K$ and $r$ also vanish ($G$ stays finite while $b$ and $|D|$ diverge), so $j\to1$ and the impulse itself tends to $J_{\rm res}$, independently of $e$, damping and gap. The undamped limit gives the same value, since $J\to|D|/|G_0|$ with both diverging as $1/|\Omega-\omega_j|$.

\emph{Interpretation: harmonic balance.} The net impulse of a harmonic force over a period is zero, so $J_{\rm res}$ is not a momentum injected per period. It follows from the cancellation of the resonant harmonic. A periodic train of impulses $J$ acting on mode $j$ with participation $\bm g^\top\bm\phi_j$ is the modal force $-J\bm g^\top\bm\phi_j\sum_k\delta(t-t_i-kT)=-(J\bm g^\top\bm\phi_j/T)\big[1+2\sum_{m\ge1}\cos m\Omega(t-t_i)\big]$, whose fundamental harmonic has amplitude $2J|\bm g^\top\bm\phi_j|/T$. At $\Omega=\omega_j$ a bounded response of an undamped mode requires the resonant component of the total modal force to vanish, so the impulse-train harmonic must oppose the drive $f_j\cos\Omega t$ with equal amplitude:
\begin{equation}
\frac{2J}{T}\,|\bm g^\top\bm\phi_j|=|f_j|\quad\Longleftrightarrow\quad J=J_{\rm res}.
\end{equation}
With weak damping the cancellation is nearly complete. The result assumes an isolated primary pole of a contact-active ($\bm g^\top\bm\phi_j\ne0$), directly excited ($f_j\ne0$) mode; a primary pole that coincides with a subharmonic pole of another mode, $\omega_j=\omega_k/n$, requires the joint balance of both modes. The impulse at a primary resonance is therefore finite, not suppressed; whether it is large or small compared with the peaks near impact resonances depends on the modal forcing.
\end{enumerate}

\begin{table}[!htbp]
\caption{Near-pole behavior, frozen variant with short-circuited load (striker and receiver modes decouple). Left: resonant-mode contribution to the damped $G$ at its extrema and velocity memory at the pole, divided by the formulas $p_j/(4\pi n\zeta_j\omega_j)$ and $p_j/(2\pi n\zeta_j)-\tfrac12\sum_kp_k$; $\Lambda$ at the pole. At the pole, $G$ equals the other mode's contribution to within 0.3\%. Right: $J_{\rm env}$ at the primary resonance divided by $J_{\rm res}$, Eq.~\eqref{eq:Jres}, for two damping ratios ($A=1$~m/s$^2$; removed variant in the last two rows).}
\label{tab:poles}
\begin{ruledtabular}
\begin{tabular}{lccccclcc}
Pole & $\zeta_j$ & extrema/formula & $H$/formula & $\Lambda$ & & Mode & $\zeta=1\%$ & $\zeta=0.1\%$ \\
\hline
receiver, $n=1$ (1.826 Hz) & 0.010 & 0.999 & 1.002 & 5.3 & & frozen, receiver & 0.986 & 0.999 \\
receiver, $n=2$ (0.913 Hz) & 0.010 & 0.998 & 1.013 & 2.7 & & frozen, striker & 0.997 & 0.999 \\
striker, $n=1$ (2.483 Hz) & 0.005 & 1.000 & 1.001 & 21.2 & & removed, striker & 0.987 & 0.999 \\
striker, $n=2$ (1.242 Hz) & 0.005 & 0.999 & 1.001 & 10.6 & & removed, receiver & 0.996 & 0.999 \\
\end{tabular}
\end{ruledtabular}
\end{table}

\subsection{Load correction}
With a finite load the piezoelectric branch adds a frequency-dependent stiffness to the beam. For harmonic motion $x=\hat xe^{i\omega t}$, the force $\vartheta\hat v$ moved to the left-hand side is $[\Delta k(\omega)+i\omega c_e(\omega)]\hat x$ with
\begin{equation}
\Delta k(\omega)=\frac{\vartheta^2}{C_p}\frac{(\omega RC_p)^2}{1+(\omega RC_p)^2},\qquad c_e(\omega)=\frac{\vartheta^2R}{1+(\omega RC_p)^2}.
\end{equation}
As a heuristic, we evaluate $\Delta k$ at each mode's own frequency, $\omega_j^2=\mathrm{eig}_j\big[\M^{-1}(\K+\Delta k(\omega_j)\bm e_x\bm e_x^\top)\big]$ by fixed-point iteration, and insert these modes in Eq.~\eqref{eq:G0_sm}. The resulting modes do not belong to a single conservative eigenproblem, because each uses a different stiffness, so the corrected $G_0$ is an approximation, not a theorem. Table~\ref{tab:shift} compares its zeros with those of the exact damped $G$ and with the maxima of the impulse and of the power.

\begin{table}[!htbp]
\caption{Location (Hz) of the impact resonances: zero of $G_0$ with short-circuit modes, zero of $G_0$ with load-corrected modes, zero of the exact damped $G$, and the maxima of the upper-branch impulse $J$ (all orbits) and of the power $P$ (valid orbits) at $A=0.1$~m/s$^2$. ``--'': the damped $G$ has no positive-slope zero in the window.}
\label{tab:shift}
\begin{ruledtabular}
\begin{tabular}{lccccc}
Variant (window) & $G_0$, short circuit & $G_0$, loaded & damped $G$ & $J_{\max}$ & $P_{\max}$ \\
\hline
frozen (1.95--2.30) & 2.1015 & 2.1206 & 2.1084 & 2.106 & 2.112 \\
removed (3.00--3.45) & 3.3055 & 3.3800 & 3.3802 & 3.209 & 3.209 \\
free (1.70--1.90) & 1.8085 & 1.8295 & 1.8357 & 1.771 & -- \\
free (1.95--2.15) & 2.0350 & 2.0501 & 2.0440 & 2.057 & 2.118 \\
free (2.62--2.84) & 2.7619 & 2.7941 & -- & 2.709 & 2.810 \\
\end{tabular}
\end{ruledtabular}
\end{table}

The load correction raises the zeros by 0.7--2.3\%, most for the removed variant. The reason is not a stronger coupling: its coupling coefficient is smaller ($\kappa^2=0.10$ against 0.17, because its beam is stiffer). Its receiver mode (4.08~Hz) lies above the corner frequency $1/(2\pi RC_p)=3.16$~Hz of the load, where the load acts nearly as an open circuit and $\Delta k$ approaches $\vartheta^2/C_p$, whereas the receiver modes of the other variants (1.6--1.8~Hz) lie below it. For the removed variant the loaded zero and the damped zero agree to $2\times10^{-4}$~Hz; for the others they differ by up to 0.6\%, because the mechanical damping also shifts the zeros. For the free variant, the conservative zero at 2.762~Hz has no positive-slope damped counterpart: it lies 2\% below the pole at $5.648/2=2.824$~Hz, the second subharmonic of the most strongly damped mode (the pendulum mode), whose damped extrema are smaller than the contribution of the other modes. The maxima of $P$ in the free windows sit on admissibility boundaries of the period-one orbit (Sec.~\ref{sec:multi}).

\subsection{Existence boundaries: folds, not grazing}
At small forcing a peak can be cut off before the resonance by the fold of Sec.~\ref{sec:law}. For the removed variant at $A=0.1$~m/s$^2$, $r\approx1.05$ near the peak, so the period-one branch lies in the two-branch regime and ends in the fold at 3.31~Hz, below the loaded zero at 3.380~Hz; the impulse saturates at 3.22~Hz and peaks at 3.21~Hz. As the forcing grows, $r$ falls below 1, the fold disappears and the peak moves towards the zero: 3.30, 3.34 and 3.35~Hz at $A=0.3$, 1 and 10~m/s$^2$. For the frozen variant the impulse maximum at large forcing converges to 2.122~Hz, against the loaded zero at 2.121~Hz, but the orbit there is inadmissible (Table~\ref{tab:env}). The 3\% offset between the short-circuit zero and the peak of the removed variant at $A=0.1$~m/s$^2$ is therefore an effect of the gap ratio, not of piezoelectric stiffening (\code{s6\_resonance\_shift.py}).

\section{Beyond one impact per period}
\label{sec:multi}

\subsection{Periodic orbits with several impacts}
When the period-one orbit is inadmissible, the construction of Sec.~\ref{sec:p1} generalizes to $n$ impacts at unknown times $t_1<\dots<t_n$ within a period $P=mT$, with impulses $J_1,\dots,J_n$. The impulses of type $l$ recur at $t_l+jP$, so their accumulated effect just before impact $k$ is
\begin{equation}
\sum_{j\ge0}e^{\As(\tau_{kl}+jP)}\bm b=e^{\As\tau_{kl}}(\I-e^{\As P})^{-1}\bm b\equiv\bm w_{kl},\qquad \tau_{kl}=(t_k-t_l)\bmod P\in(0,P],
\end{equation}
with $\tau_{kk}=P$. The state before impact $k$ is $\bm z_k^-=\mathrm{Re}[\bm Ze^{i\Omega t_k}]-\sum_lJ_l\bm w_{kl}$. For given times, Newton's law at every impact is linear in the impulses,
\begin{equation}
\Big[\frac{\I}{(1+e)m_*}+\mathsf H\Big]\bm J=\bm V,\qquad \mathsf H_{kl}=\cvel\cdot\bm w_{kl},\qquad V_k=\cvel\cdot\mathrm{Re}[\bm Ze^{i\Omega t_k}],
\end{equation}
and the $n$ gap conditions $\cpos\cdot\bm z_k^-=\Delta_0$ determine the $n$ times. We solve them with Powell's hybrid method (MINPACK through SciPy~\cite{Virtanen2020}), seeded with impact times taken from a simulation. A solution is accepted when the residual converges, all impulses are positive, the gap stays open between impacts (sampled on 400 points per interval), and the monodromy $\prod_k\Sa_ke^{\As\Delta_k}$, with $\Delta_k$ the interval preceding impact $k$, has all eigenvalues inside the unit circle. For $n=m=1$ the method reduces exactly to Sec.~\ref{sec:p1} (unit test).

\subsection{Bifurcations of the free variant}
\begin{figure}[!htbp]
\includegraphics[width=0.78\textwidth]{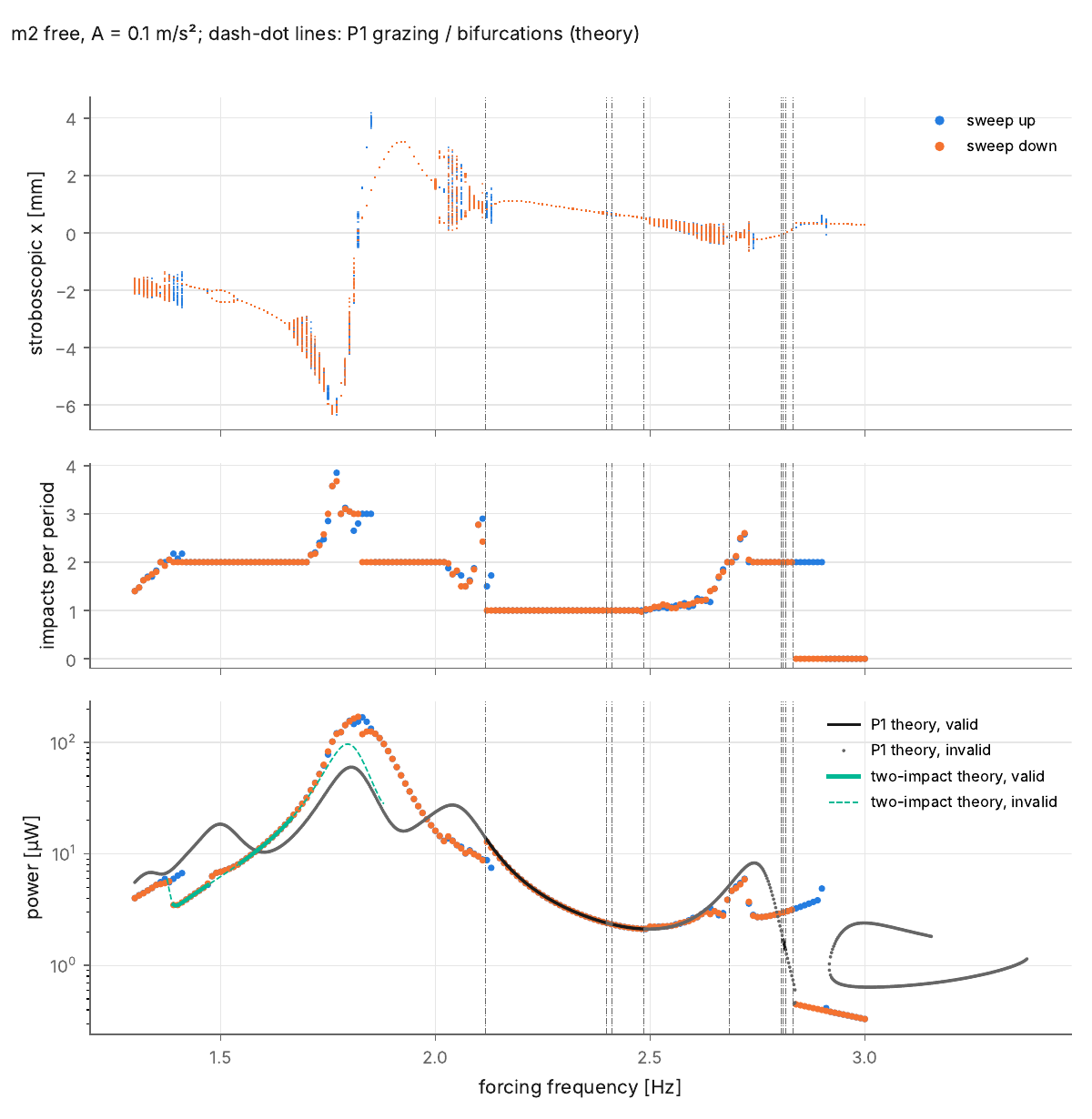}
\caption{Free variant at $A=0.1$~m/s$^2$. Top: stroboscopic tip deflection; middle: impacts per forcing period; bottom: mean power. Dots: up and down sweeps of the full model. Lines: period-one theory (solid where valid) and two-impact theory. Dash-dot lines: grazing, fold and other bifurcation points of the period-one orbit.}
\label{fig:bif}
\end{figure}

Figure~\ref{fig:bif} summarizes the free variant at $A=0.1$~m/s$^2$, with up and down frequency sweeps of the full model (each run starts from the final state of the previous one). The period-one theory gives the following sequence:
\begin{itemize}
\item inadmissible on 1.30--2.116~Hz, where the striker would pass through the pad between impacts; the orbit becomes admissible at 2.116~Hz, where its trajectory between impacts grazes the pad (a second contact with zero velocity);
\item a Neimark--Sacker interval on 2.399--2.411~Hz (complex multipliers at about $72^\circ$);
\item period doubling at 2.486~Hz;
\item grazing of the trajectory between impacts at 2.684 and 2.806~Hz (loss and recovery of admissibility), period doubling at 2.809~Hz and a Neimark--Sacker point at 2.816~Hz;
\item grazing of the impact-free motion at 2.833~Hz ($r=1$), where a second, unstable branch is born with zero impulse, and the fold of the two branches at 2.839~Hz, beyond which no impacting period-one orbit exists; the simulations show hysteresis on 2.83--2.90~Hz between impacting and non-impacting states.
\end{itemize}
The two-impact orbit exists on 1.375--1.880~Hz and is stable and admissible at 43 of 103 frequencies; the simulations follow it on 1.38--1.70~Hz. Near 1.8~Hz the motion has three or more impacts per period: a period-two orbit with six impacts per two forcing periods at 1.82~Hz, and irregular motion at 1.80~Hz. This is the single-oscillator scenario near resonance described by Goodman and Simpson~\cite{GoodmanSimpson2026}: a period-one orbit loses admissibility through second-impact grazing, followed by multi-impact and period-doubled motion.

\begin{table}[!htbp]
\caption{Multi-impact orbits of the free variant: semi-analytical solution against simulation, and comparison with the inadmissible period-one solution at the same frequency.}
\label{tab:multi}
\small
\begin{ruledtabular}
\begin{tabular}{lllll}
$\Omega/2\pi$ & Orbit & Power, theory & Power, simulation & Impulse per period (N\,s), P1 $\to$ multi \\
\hline
1.60 Hz & two impacts per period & 11.97 $\mu$W & 12.06 $\mu$W & -- \\
1.87 Hz & two impacts per period & 103.5 $\mu$W & 109.4 $\mu$W & $4.5\times10^{-4}\to3.1\times10^{-3}$ \\
1.88 Hz & two impacts per period & 96.1 $\mu$W & 96.8 $\mu$W & -- \\
1.82 Hz & six impacts per $2T$ & 168.6 $\mu$W & 169.9 $\mu$W & $1.2\times10^{-3}\to3.8\times10^{-3}$ \\
\end{tabular}
\end{ruledtabular}
\end{table}

These comparisons validate the multi-impact construction; they do not test the period-one geometry or the scalar restitution law of Sec.~\ref{sec:law}, which concern one impact per period. The power gained near the main peak does not come from ``harvesting on an unstable branch''. The period-one solution there is inadmissible, hence unphysical, and the multi-impact motion delivers three to seven times its total impulse per period (Table~\ref{tab:multi}).

\section{Numerical methods for the full model}
\label{sec:numerics}

\subsection{Event-driven integration}
The trajectory alternates between free flight and, occasionally, persistent contact. Free flight is integrated with the explicit embedded Runge--Kutta method DOP853~\cite{Hairer1993} (SciPy implementation~\cite{Virtanen2020}) with relative tolerance $10^{-10}$, absolute tolerances $10^{-10}$ times the characteristic scale of each state component, and a maximum step of one tenth of the shortest natural period. The impact condition $\delta=0$ with $\dot\delta>0$ is a terminal event located by root finding on the dense output, so impact instants are accurate to near the integration tolerance. At each event the impact law~\eqref{eq:newton_sm} is applied with the configuration-dependent effective mass, and integration restarts.

\subsection{Chattering and persistent contact}
A sequence of impacts can accumulate in finite time (the ``Zeno'' behavior of a bouncing ball). When the approach speed falls below $10^{-6}d_1\omega_1$, or when 64 impacts occur within $10^{-3}$ of the shortest natural period, the impact is made plastic and, if the contact force is compressive, the system switches to persistent contact. There the unilateral constraint $\delta=0$ is enforced with a Lagrange multiplier $P\ge0$, stabilized against drift by Baumgarte's method~\cite{Baumgarte1972} with $\ddot\delta+2\omega_c\dot\delta+\omega_c^2\delta=0$ and $\omega_c=20\,\omega_{\max}$. Contact ends when the unstabilized multiplier crosses zero. If the bodies are pressed together by a relative acceleration $a_c>0$, the impacts left out after the approach speed has fallen to $v_{\rm stick}$ would have lasted $2ev_{\rm stick}/[(1-e)a_c]$ in total; for the baseline ($v_{\rm stick}=6\times10^{-7}$~m/s, $a_c\sim1$~m/s$^2$) this is a few microseconds, negligible against the forcing period.

\subsection{Steady state, classification and validity}
Each steady run of the sweeps integrates 200 forcing periods from rest and averages over the last 60. A run is classified as period-one when the stroboscopic state is $T$-periodic and there is exactly one impact per period; Sec.~\ref{sec:adaptive} checks this criterion and the length of the runs with an adaptive procedure. A run is valid when (i)~$|x|/L_b\le0.1$, which keeps the single-mode geometry accurate; (ii)~the peak strain stays below $\varepsilon_{\rm lim}=5\times10^{-4}$; and (iii)~the vertical misalignment of the striker at impact stays within the pad half-height of 5~mm. Typical runs take 0.2--2~s of wall time.

\subsection{Verification}
The test suite (\code{pytest}) checks the implementation at every level; Table~\ref{tab:tests} summarizes it.

\begin{table}[!htbp]
\caption{Verification tests.}
\label{tab:tests}
\begin{ruledtabular}
\begin{tabular}{p{0.25\linewidth}p{0.67\linewidth}}
Test & What it checks \\
\hline
Shape integrals & the rationals of Table~\ref{tab:shape} by quadrature \\
Bimorph & homogeneous-section limit of $EI$; series and parallel relations \\
EOM against SymPy & accelerations from an independent Lagrangian derivation, all variants, with tilt, forcing, voltage and contact force \\
Linear spectrum & eigenvalues of the numerical Jacobian against closed-form frequencies \\
Energy conservation & undamped, open circuit, no impacts: drift below $10^{-9}$ over 8~s \\
Energy ledger & with forcing, damping and impacts: residual below $10^{-9}$ \\
Impact law & $\dot\delta^+=-e\dot\delta^-$, impulse direction, energy loss, $M_1$, $M_2(\varphi)$, single-impact formulas \\
Convergence & final state and impact times converge as the tolerance is tightened \\
Chattering & a bounce sequence resolved impact by impact, then persistent contact with $\delta\approx0$ \\
Linear theory & $\As$ equals the Jacobian of the full model; capture bound against brute force; orbit conditions; undamped limits \\
Closed form against simulation & impact times within $2\times10^{-3}T$, impulses within 1\% \\
Multi-impact orbits & reduction to period one; two-impact orbit against simulation at 1.6~Hz \\
Load-corrected modes & reduction to short circuit without coupling; large-forcing peak at the loaded zero \\
Scale invariance & rescaling time by $s=1.7$ reproduces the trajectory (Sec.~\ref{sec:generality}) \\
FE receiver & low modes against Ritz; exact modal truncation; Rayleigh default; mesh convergence \\
Compliant contact, friction & Hertz contact recovers Newton's power off resonance; energy ledger closes with friction \\
Impulse structure & branches, fold and grazing of Eq.~\eqref{eq:circle_sm}; Prop.~S4; elasticity~\eqref{eq:elast} against finite differences \\
Energy and power & identities~\eqref{eq:dE2} and \eqref{eq:Pdec} against the closed-form orbit; $\Lambda_i\ge0$ \\
Poles & damped $G$ and $H$ near $\omega_j/n$; primary-resonance limit~\eqref{eq:Jres} \\
\end{tabular}
\end{ruledtabular}
\end{table}

\subsection{Convergence with the tolerance}
Table~\ref{tab:tol} reports the impact phase, impulse and power of three period-one cases for relative tolerances from $10^{-6}$ to $10^{-12}$, against the $10^{-12}$ run. Below $10^{-8}$ the step is limited by the maximum step size, so the runs at $10^{-8}$ and $10^{-6}$ coincide. All quantities converge to better than $10^{-7}$; the energy residual at $10^{-12}$ is below $10^{-10}$.

\begin{table}[!htbp]
\caption{Changes relative to the run at $\mathrm{rtol}=10^{-12}$ (absolute for the phase, in units of $T$; relative for impulse and power), 200 periods from rest, averages over the last 60.}
\label{tab:tol}
\small
\begin{ruledtabular}
\begin{tabular}{lccc}
Case, rtol & phase & impulse & power \\
\hline
frozen 2.10 Hz, $10^{-10}$ / $10^{-8}$ & $3\times10^{-10}$ / $6\times10^{-10}$ & $8\times10^{-10}$ / $8\times10^{-10}$ & $2\times10^{-9}$ / $2\times10^{-10}$ \\
removed 3.20 Hz, $10^{-10}$ / $10^{-8}$ & $1\times10^{-10}$ / $1\times10^{-8}$ & $4\times10^{-9}$ / $4\times10^{-8}$ & $5\times10^{-9}$ / $8\times10^{-8}$ \\
free 2.20 Hz, $10^{-10}$ / $10^{-8}$ & $3\times10^{-10}$ / $5\times10^{-11}$ & $2\times10^{-9}$ / $4\times10^{-9}$ & $1\times10^{-9}$ / $7\times10^{-9}$ \\
\end{tabular}
\end{ruledtabular}
\end{table}

\subsection{Floquet multipliers of the full model}
\label{sec:floquet}
Energy conservation tests the integrator but not the location of bifurcations. We therefore computed the multipliers of the full nonlinear model directly. After 600 periods on the orbit, the stroboscopic map was sampled half a period after an impact, and its Jacobian was obtained by central differences (perturbations of $10^{-6}$ times each state scale, one impact per map in every perturbed run). Table~\ref{tab:floquet} compares the spectral radius with the closed form; the complex multipliers agree similarly. The differences, 0.01--0.5\%, are of the size expected from the geometric nonlinearities at these amplitudes.

\begin{table}[!htbp]
\caption{Largest Floquet multiplier modulus: finite differences of the full model against the closed form (\code{s11\_numerical\_checks.py}, part \code{floquet}).}
\label{tab:floquet}
\begin{ruledtabular}
\begin{tabular}{lccc}
Case ($A=0.1$ m/s$^2$) & full model & closed form & fixed-point defect \\
\hline
frozen, 2.10 Hz & 0.8214 & 0.8203 & $1\times10^{-11}$ \\
frozen, 2.60 Hz & 0.9394 & 0.9387 & $3\times10^{-12}$ \\
removed, 3.20 Hz & 0.7865 & 0.7864 & $7\times10^{-11}$ \\
free, 2.20 Hz & 0.8545 & 0.8500 & $3\times10^{-10}$ \\
\end{tabular}
\end{ruledtabular}
\end{table}

\subsection{Adaptive steady state}
\label{sec:adaptive}
To check the fixed run length, every case of the frequency sweep was re-run in blocks of 100 periods (up to 1000) until the full stroboscopic state became $m$-periodic ($m\le8$) to a relative tolerance of $10^{-6}$, or, for non-periodic motion, until the mean power of two consecutive blocks agreed within 1\%; quantities were then measured over 60 further periods. The median run needed 200 periods and the longest 1000; four irregular cases did not meet either criterion. For the 96 runs with one impact per period, the power changed by at most $5\times10^{-5}$. Five runs that the original criterion (one impact per period, impact-phase spread below $10^{-4}T$) had called period-one are weakly period-doubled or subharmonic with one impact per period; their power is unchanged, and they are excluded from the validation of Sec.~\ref{sec:validation}. For the other runs the median power change was $3\times10^{-9}$ and the 90th percentile 1.3\%; the largest changes (up to 74\%) occur in irregular motion with sparse impacts, whose averages converge slowly.

\section{Accuracy and accessibility of the closed form}
\label{sec:validation}

\subsection{Accuracy}
The frequency sweep of Letter Fig.~2 comprises 342 steady simulations (three variants, $A=0.1$ and 0.3~m/s$^2$, 1.2--4.0~Hz). Table~\ref{tab:accounting} classifies them against the closed form. Of the 96 runs that settle on one impact per period, 94 have a stable admissible closed-form counterpart; across them the median power error is 0.23\%, and for the 91 strain-valid runs the largest error is 5.5\% and the 95th percentile 2.6\%. The two runs without a counterpart are strain-invalid (2.9--3.4 times the strain limit, striker swings of $36$--$41^\circ$), where the linearized orbit is inadmissible. These statistics concern the period-one regime only; they do not measure accuracy in the multi-impact or irregular regimes, for which Sec.~\ref{sec:multi} gives separate comparisons.

\begin{table}[!htbp]
\caption{The 342 runs of the frequency sweep, classified by the simulation (from rest, adaptive steady state) and by the closed form.}
\label{tab:accounting}
\begin{ruledtabular}
\begin{tabular}{lcc}
& theory: valid period-one orbit & theory: none \\
\hline
simulation: one impact per period & 94 & 2 \\
simulation: impact-free & 15 & 61 \\
simulation: several impacts per period, subharmonic or irregular & 17 & 153 \\
\end{tabular}
\end{ruledtabular}
\end{table}

\subsection{Accessibility and multistability}
At 32 of the 126 frequencies where the closed form predicts a valid orbit, the simulation started from rest reaches another attractor. In 15 cases, all in the two-branch regime ($r=1.8$--6.2), it is the impact-free motion, which coexists with the impacting orbit born in the fold. In the other 17 it is motion with two impacts per period (8), subharmonic motion (5) or irregular motion (4). To quantify accessibility, we integrated from 40 random initial states (angles, deflection and velocities drawn uniformly, gap open) at eight frequencies (Table~\ref{tab:basins}). Where the closed-form orbit was reached, its power was reproduced to the precision of the model.

\begin{table}[!htbp]
\caption{Attractors reached from 40 random initial states ($A=0.1$~m/s$^2$; adaptive steady state, up to 800 periods).}
\label{tab:basins}
\begin{ruledtabular}
\begin{tabular}{lll}
Case & attractors (number of runs) & closed form \\
\hline
frozen, 2.10 Hz & period one (40), 168.5 $\mu$W & 165.8 $\mu$W (linear) \\
removed, 3.20 Hz & period one (40), 23.36 $\mu$W & 23.36 $\mu$W \\
frozen, 2.60 Hz & period one (39), period four with 3 impacts (1) & 4.56 $\mu$W \\
frozen, 3.25 Hz ($r=4.9$) & period one (18), impact-free (22) & 1.70 $\mu$W \\
frozen, 1.60 Hz & period one (18), two impacts per period (22) & 3.28 $\mu$W \\
removed, 2.30 Hz & two impacts per period (39), period one (1) & 4.79 $\mu$W \\
free, 1.82 Hz & period two with six impacts (40), 169.9 $\mu$W & 168.6 $\mu$W (six impacts) \\
free, 2.04 Hz & irregular (40), 11--14 $\mu$W & none valid \\
\end{tabular}
\end{ruledtabular}
\end{table}

\section{Generality across designs}
\label{sec:generality}

\subsection{Dimensional consistency and similarity}
\label{sec:similarity}
If time is rescaled by a factor $s$ and the parameters are transformed so that every dimensionless group is unchanged ($g\to s^2g$, elastic moduli $\to s^2$, $s_{11}^E\to s_{11}^E/s^2$, $d_{31}\to d_{31}/s$, $R\to R/s$, $A\to s^2A$, $\Omega\to s\Omega$), the trajectory must map onto itself; a test with $s=1.7$ reproduces it to the integration tolerance. A second similarity concerns the closed form: Eqs.~\eqref{eq:gapclose}--\eqref{eq:J_sm} are homogeneous of degree one in $(A,\Delta_0)$, so the orbit scaled by $|D|$ depends on $A$ and $\Delta_0$ only through $r=\Delta_0/|D|\propto\Delta_0/A$. Raising $A$ at fixed gap is the same as reducing the gap at fixed $A$. The ``large-forcing'' studies below and in Table~\ref{tab:env} are therefore small-gap studies of the linear theory; whether the corresponding physical amplitudes respect the strain limit and the small-angle assumption must be checked separately, and for the device at $A\ge1$~m/s$^2$ they do not. A gap of 1/30~mm at $A=0.1$~m/s$^2$ gives the same theory as $A=3$~m/s$^2$ with the 1~mm gap.

\subsection{Random designs}
Two hundred feasible designs were drawn with a fixed seed (20261212) from the ranges in Table~\ref{tab:ranges}; infeasible draws were rejected. Each design was analyzed in the free and frozen variants, giving 400 systems. These designs explore parameter variability within one architecture (pendulum striker, single-mode beam, optional pendulum); they do not establish structural generality, which rests on the theorems of Secs.~\ref{sec:p1}--\ref{sec:resonances}.

\begin{table}[!htbp]
\caption{Sampling ranges of the random designs (uniform distributions).}
\label{tab:ranges}
\begin{ruledtabular}
\begin{tabular}{llll}
$\mu_1$ & 0.3--5.0 & striker arm $d_1$ & 20--60 mm \\
$\mu_2$ & 0.2--4.0 & internal arm $l_2$ & 20--60 mm \\
$\lambda_g$ & 0.10--0.85 & restitution $e$ & 0.50--0.95 \\
beam damping $\zeta_b$ & 0.2--2\% & pivot damping & 0.2--2\% \\
\end{tabular}
\end{ruledtabular}
\end{table}

\subsection{One-to-one matching of zeros and impulse maxima}
For every interval between consecutive poles $f_j/n$ of the load-corrected $G_0$ (contact-active modes only; no coincident poles occurred) in the band $[0.6\min f_j,1.3\max f_j]$, the zero of $G_0$ was found by bracketed root finding between the two poles. The monotonicity of $G_0$ was verified on 400 points in every one of the 2447 intervals. The upper-branch impulse was evaluated on 80 points per interval, and every local maximum was refined by bounded maximization. Each zero was matched to the nearest interior maximum in its own interval, and the offset is reported relative to the interval width (local pole spacing) as well as to the frequency (\code{s10\_resonance\_matching.py}). The forcing was $A=3$~m/s$^2$ (small $r$) and, for comparison, 0.3~m/s$^2$. Offsets are measured in units of the interval width because a tolerance relative to the frequency is too lenient where poles are dense.

\begin{table}[!htbp]
\caption{Matching of the 2447 zeros of $G_0$ to impulse maxima in their own pole interval, by the type of the bounding poles: share of zeros with a maximum, median and 90th percentile of the offset in units of the interval width, median offset relative to the frequency, and share of matched maxima realized by a stable admissible period-one orbit (\code{s10b\_matched\_validity.py}). Values at $A=3$~m/s$^2$; at 0.3~m/s$^2$ in brackets.}
\label{tab:matching}
\begin{ruledtabular}
\begin{tabular}{lcccccc}
Interval bounded by & intervals & with a maximum & width offset, median (p90) & relative offset & realized \\
\hline
two natural frequencies & 229 & 98\% (99\%) & 0.020 (0.064) & 0.5\% & 36\% (54\%) \\
a natural frequency and a subharmonic & 1111 & 71\% (67\%) & 0.118 (0.454) & 2.7\% & 17\% (18\%) \\
two subharmonics & 1107 & 85\% (81\%) & 0.140 (0.340) & 2.3\% & 4\% (7\%) \\
all & 2447 & 80\% (76\%) & 0.112 (0.363) & 2.2\% & 13\% (17\%) \\
\end{tabular}
\end{ruledtabular}
\end{table}

\emph{Damped zeros.} The damped $G$ crosses zero with positive slope in 56\% of the intervals (median $\Lambda=0.16$ at the crossing) and with negative slope, near poles, 823 times (median $\Lambda=1.5$), as Sec.~\ref{sec:poles} predicts. Where a positive-slope damped zero exists, 96\% of the intervals have an impulse maximum, at a median distance of 0.075 interval widths from that zero; where damping has removed it, 60\% still do. \emph{Saturation.} The matched maxima lie closer to the saturation points (median 0.079 widths) than to the zeros of $G_0$ (0.112), and the median of $\Phi$ at the maxima is 0.96. \emph{Clustering.} Per system, the median share of matched zeros is 86\% and the median of the per-system median offset 0.10 widths (90th percentile 0.20), so the pooled statistics are not dominated by a few designs. \emph{Realization.} The shares in the last column of Table~\ref{tab:matching} are fractions of the matched maxima (1956 at $A=3$~m/s$^2$, 1870 at 0.3~m/s$^2$), not of all intervals. Most maxima in intervals bounded by subharmonics are not realized: a period-one orbit at such a frequency spends several natural periods between impacts and would cross the stop, so it is inadmissible (admissible in 7--10\% of these intervals), and multi-impact motion takes over. In the highest interval, 52\% (67\%) are realized. \emph{Interpretation.} The zeros of $G_0$ and the impulse maxima are spectral properties: they say where the memory of earlier impacts can close the gap and saturate the impulse. Whether period-one motion realizes them is a dynamical question of admissibility and stability, and over these designs the answer is positive for only 13\% (17\%) of the matched maxima. Spectral impact resonances are therefore far more common than realizable ones, and resonance design from the spectrum of the contact alone overestimates the usable resonances, most strongly in intervals bounded by subharmonics.

\subsection{Restitution across designs}
\begin{figure}[!htbp]
\includegraphics[width=0.85\textwidth]{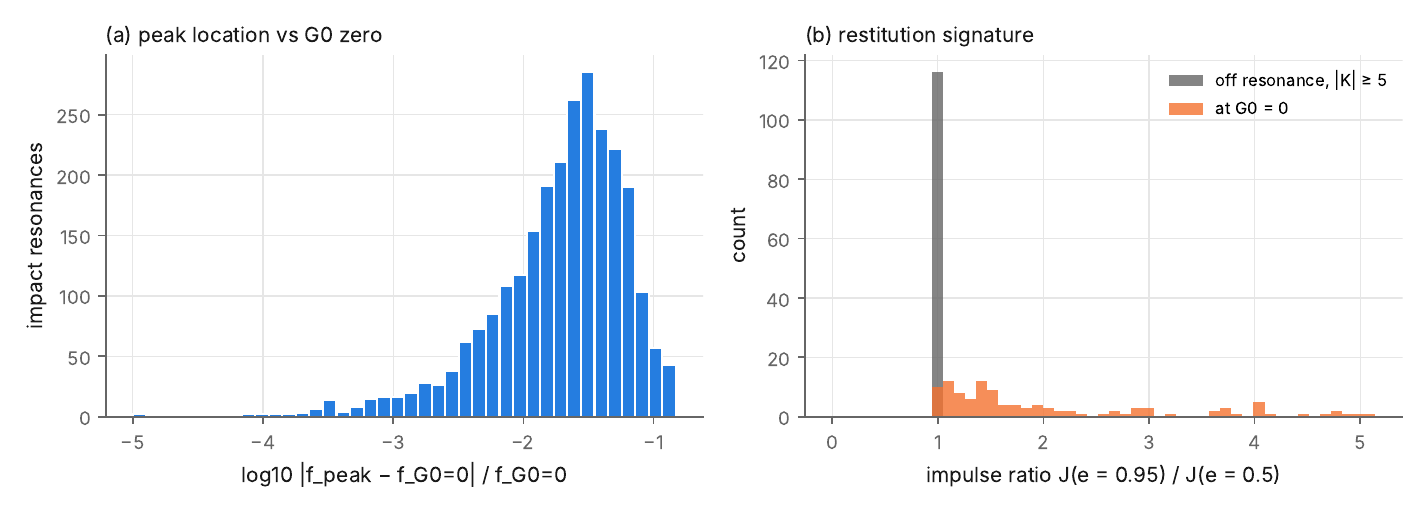}
\caption{Random designs. (a) Distance, relative to the frequency, between impulse maxima and the nearest load-corrected zero of $G_0$, pooled over all intervals; Table~\ref{tab:matching} gives the one-to-one matching in units of the interval width. (b) Restitution ratio $J(0.95)/J(0.5)$ at the zeros of $G_0$ and at off-resonance points with $|K|\ge5$.}
\label{fig:gen}
\end{figure}

Over 15\,381 (design, variant, frequency) points, the median of $J(0.95)/J(0.5)$ is 1.54 for $|K|<0.3$, 1.36 for $0.3\le|K|<1$, 1.09 for $1\le|K|<3$, 1.021 for $3\le|K|<10$ and 1.002 for $|K|\ge10$ (Fig.~\ref{fig:gen}b). The ratio is not a function of $|K|$ alone: by Eq.~\eqref{eq:ratio} it also depends on $\Lambda$, on $r$ and on the sign of $K$, which explains the scatter below $|K|\approx3$. Across 24 period-one runs of the full model on random designs the median power error of the closed form is 0.11\% and the maximum 10.8\%; the maximum occurs at a design whose orbit lies near an admissibility boundary.

\section{Robustness to the modeling choices}
\label{sec:robust}

\begin{figure}[!htbp]
\includegraphics[width=\textwidth]{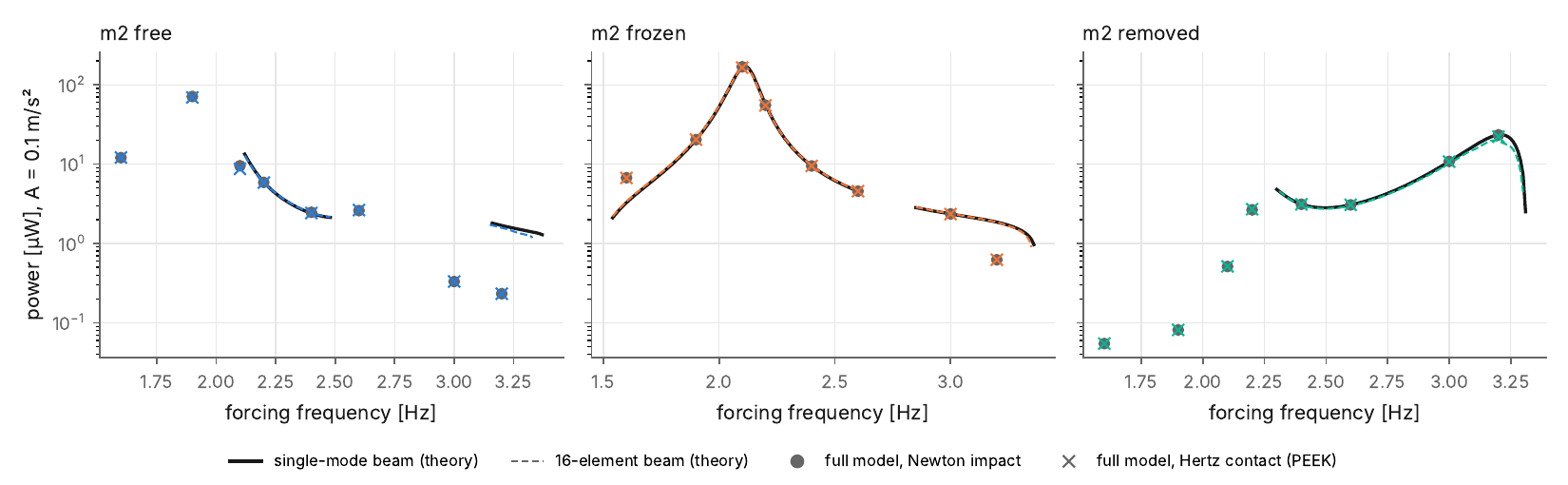}
\caption{Robustness at $A=0.1$~m/s$^2$. Lines: period-one theory with the single-mode beam (solid) and with the 16-element beam (dashed). Symbols: full model with Newton's law (circles) and with a Hertzian contact on a PEEK pad (crosses).}
\label{fig:robust}
\end{figure}

Three idealizations of the model were relaxed one at a time, on the baseline at $A=0.1$~m/s$^2$: the rigid-body impact law, the single beam mode and the frictionless pivots. Figure~\ref{fig:robust} summarizes the comparison and the subsections give the details.

\subsection{Compliant contact}
\label{sec:contact}
Newton's law was replaced by a continuous contact force with Hertzian stiffness and hysteretic damping~\cite{HuntCrossley1975,Flores2011},
\begin{equation}
P=K_c\,\delta^{3/2}\Big[1+\frac{8(1-e)}{5e}\frac{\dot\delta}{\dot\delta^-}\Big],\qquad K_c=\tfrac43E^*\sqrt{R_s},\qquad \frac{1}{E^*}=\frac{1-\nu_1^2}{E_1}+\frac{1-\nu_2^2}{E_2},
\end{equation}
active while $\delta>0$ (penetration) and $P>0$. The striker is a steel sphere ($E_1=200$~GPa, $\nu_1=0.3$) of radius $R_s=8.3$~mm (the radius of a 19~g steel sphere). Two pads were tested: PEEK ($E_2=3.6$~GPa, $\nu_2=0.38$; $K_c=5.0\times10^8$~N\,m$^{-3/2}$) and steel ($K_c=1.3\times10^{10}$~N\,m$^{-3/2}$)~\cite{Johnson1985}. Contacts last 0.07--0.45~ms.

\emph{Numerics.} Contact onset and release are terminal events. Inside a contact the step is limited to $1/40$ of the Hertzian contact time; in long contacts (chattering, beyond five contact times) the integrator switches to the implicit LSODA method. The reference speed $\dot\delta^-$ in the damping term is floored at 5~mm/s, so that the law stays finite in slow contacts. The energy ledger, with the contact work, closes to $10^{-9}$.

\emph{Results.} The median power change is 0.36\% (PEEK) and 0.33\% (steel). The Flores law with nominal $e=0.8$ realizes an effective restitution, measured from the rebound velocities, of $e_{\rm eff}\approx0.788$. Inserting $e_{\rm eff}$ into the closed form predicts the larger changes near resonance (Table~\ref{tab:contact} and Fig.~\ref{fig:mech}a). Off resonance the changes are below 1\%, and there the prediction can miss even the sign (frozen variant at 1.6~Hz: $+0.85\%$ predicted, $-0.63\%$ simulated): at this level, the finite contact duration, which shifts the impact phase and excites the beam during contact, matters as much as the change of $e$. We therefore claim only that, for contacts much shorter than the periods of the modes they excite (here at most 0.45~ms against 11~ms for the second beam mode), compliance acts mainly through $e_{\rm eff}$; longer contacts can change the impact phase, the modal excitation and the bifurcations, which this study does not test. In the multi-impact and irregular regimes of the free variant, averages over 500 periods change by $-1.0\%$ (PEEK) and $-1.2\%$ (steel) at 2.1~Hz; at 3.0~Hz impacts are sparse (0.04 per period) and the $0.33~\mu$W response changes by $+4\%$ with the steel pad.

\begin{table}[!htbp]
\caption{Power change caused by the compliant contact: closed form with $e_{\rm eff}$ against simulation, for selected period-one cases (all cases are in \code{studies/out/s7b\_mechanisms.json}).}
\label{tab:contact}
\begin{ruledtabular}
\begin{tabular}{lccc}
Case & $e_{\rm eff}$ (PEEK, steel) & Closed form (PEEK, steel) & Simulation (PEEK, steel) \\
\hline
frozen, 2.1 Hz (at resonance) & 0.7883, 0.7885 & $-2.58\%$, $-2.54\%$ & $-2.49\%$, $-2.57\%$ \\
frozen, 2.2 Hz & 0.7883, 0.7885 & $-0.61\%$, $-0.60\%$ & $-0.86\%$, $-0.64\%$ \\
frozen, 1.6 Hz & 0.7892, 0.7887 & $+0.85\%$, $+0.89\%$ & $-0.63\%$, $-0.58\%$ \\
removed, 3.0 Hz & 0.7885, 0.7885 & $-1.33\%$, $-1.33\%$ & $-0.85\%$, $-1.20\%$ \\
removed, 3.2 Hz (near resonance) & 0.7884, 0.7885 & $-5.27\%$, $-5.21\%$ & $-5.18\%$, $-5.23\%$ \\
\end{tabular}
\end{ruledtabular}
\end{table}

\subsection{Higher beam modes}
\label{sec:fe}
The single-mode beam was replaced by an Euler--Bernoulli finite-element model with Hermite cubic elements and consistent mass. Each element carries the geometric stiffness of its axial compression, $N(s)=-[(m+m_2)g+\mu_bg(L_b-s)]$, evaluated at the element midpoint. The tip carries the lumped masses, the pendulum (free, frozen or absent) and the contact point, and the piezoelectric coupling acts through the tip slope, as for full-length electrodes. Rayleigh damping reproduces $\zeta_b$ on the first two modes by default; an option sets the second mode's damping ratio independently. The model is a linear system of the same form as Letter Eq.~(1), so the closed-form theory applies unchanged. An optional Galerkin projection onto the first $n$ modes separates the effect of the mode shape ($n=1$) from that of the higher modes.

\emph{Results.} The fundamental agrees with the Ritz model within 0.4\% (1.821 against 1.827~Hz with $m_2$, 4.080 against 4.080~Hz without); the second beam mode lies at 87--89~Hz. The results are mesh-converged: with 8, 16 and 32 elements the frozen peak is 166.63, 166.59 and 166.56~$\mu$W, and the impulsive mass converges at first order in the element size, as expected for a point contact. Table~\ref{tab:fe} lists the peak power at three forcing amplitudes, i.e., at gap ratios that differ by a factor of 100 (Sec.~\ref{sec:similarity}), for the Ritz beam, the full FE beam and the FE beam projected on its first mode.

\emph{Mechanism.} The higher modes act through the impact-damping number. A point impact gives the higher modes the kinetic energy $\tfrac12J^2p_h$, with $p_h$ their contact participation, and they ring down within one forcing period (the second mode completes about 26 cycles between impacts). By Proposition~S2 this energy appears in $\Lambda$, which rises by about $\tfrac12m_*p_h$, and $J_{\rm env}\propto m_*/b$ falls accordingly. For the removed variant ($m_*p_h=0.028$), at 3.36~Hz and small $r$, the FE beam has $\Lambda=0.0869$ against 0.0753 for its first mode alone, so $b$ is 8.9\% larger; together with the 2.8\% smaller $m_*$, $J_{\rm env}$ is 10.7\% smaller, and the peak power 20--23\% smaller than with the first mode alone and 12--15\% smaller than with the Ritz beam, at every amplitude. The electrical coefficient $C$ of Sec.~\ref{sec:energy} changes by less than 5\%, so the reduction comes from the impulse, not from the electrical conversion. Raising the damping ratio of the second mode from 1\% to 10\% leaves $\Lambda$ almost unchanged (0.0859), because the energy decays within a period in both cases; this is why the peak changes little with that damping (Table~\ref{tab:fe}). For the frozen variant ($m_*p_h=0.005$) the changes stay below 3\%. The difference persists when the peak is interior ($r=0.011$), so it is not an effect of an existence boundary.

\begin{table}[!htbp]
\caption{Peak power of the stable admissible period-one orbit ($\mu$W, frequency in Hz) for the Ritz beam, the 16-element FE beam and the FE beam projected on its first mode, and the impact-damping number at the peak (\code{studies/s7c\_fe\_small\_gap.py}). The gap ratio at the peak is given for the Ritz beam.}
\label{tab:fe}
\small
\begin{ruledtabular}
\begin{tabular}{llllll}
Variant, $A$ (m/s$^2$) & $r$ & Ritz & FE & FE, first mode & $\Lambda$: Ritz, FE, first mode \\
\hline
removed, 0.1 & 1.04 & 23.46 at 3.210 & 19.95 at 3.185 & 25.81 at 3.215 & 0.065, 0.069, 0.060 \\
removed, 1 & 0.11 & 2409 at 3.340 & 2051 at 3.365 & 2673 at 3.343 & 0.079, 0.087, 0.073 \\
removed, 10 & 0.011 & $2.413\times10^5$ at 3.348 & $2.131\times10^5$ at 3.375 & $2.669\times10^5$ at 3.345 & 0.080, 0.087, 0.073 \\
frozen, 0.1 & 0.25 & 170.9 at 2.113 & 166.6 at 2.110 & 169.4 at 2.110 & 0.180, 0.183, 0.183 \\
frozen, 1 & 0.027 & 9175 at 2.188 & 8990 at 2.188 & 9458 at 2.185 & 0.136, 0.138, 0.138 \\
\end{tabular}
\end{ruledtabular}
\end{table}

At $A=0.1$~m/s$^2$ and with the second mode's damping raised to 10\%, the removed and frozen peaks are 19.7 and 166.3~$\mu$W. At $A=1$~m/s$^2$ the frozen peak lies on the admissibility boundary of the period-one orbit (Sec.~\ref{sec:law}), which is why $\Phi$ is only 0.56 there.

\subsection{Pivot friction}
Coulomb torques $-\tau_i\tanh(\dot\theta_i/\varepsilon)$, with $\varepsilon=10^{-3}$~rad/s, were added at both pivots, and their dissipation was added to the energy ledger. The magnitude was estimated for a miniature ball bearing as $\tau_i=\mu_fm_igr_b$ with friction coefficient $\mu_f=0.0015$ and bore radius $r_b=1.5$~mm, giving $4.2\times10^{-7}$~N\,m (striker) and $5.5\times10^{-7}$~N\,m (internal pendulum). At this magnitude the power changes by a median 0.19\% (maximum 3.1\%); at five times it, by 0.96\% (maximum 9.2\%). The energy ledger closes to $10^{-10}$.

\section{Inertia against phase: the impact-by-impact decomposition}
\label{sec:gating}

\begin{figure}[!htbp]
\includegraphics[width=0.62\textwidth]{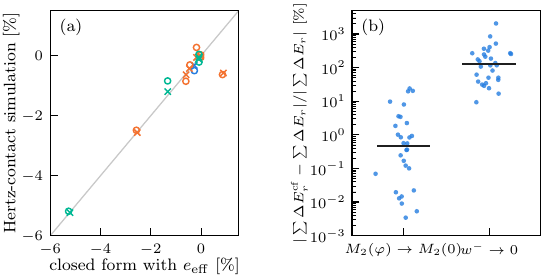}
\caption{(a)~Change in harvested power when Newton's law is replaced by a Hertzian contact (circles: PEEK pad; crosses: steel pad; colors as in Letter Fig.~2), against the closed form evaluated with the effective restitution of the contact. Line: equality. (b)~Instantaneous counterfactuals for 30 strain-admissible simulations of the free variant: relative change of the total energy delivered to the receiver by the impacts of the averaging window when $M_2(x,\varphi)$ is replaced by $M_2(x,0)$ or when $w^-$ is set to zero, with the pre-impact states held fixed. Bars: medians.}
\label{fig:mech}
\end{figure}

Equation~\eqref{eq:dK} gives the energy that each impact delivers to the receiver, exactly, from $u^-$, $w^-$, $M_1$ and $M_2$:
\begin{equation}
\Delta K_2=\frac{J^2}{2M_2}-Jw^-,\qquad J=(1+e)\,m_*(w^--u^-).
\end{equation}
For every impact of 38 steady simulations of the free variant (1.4--3.6~Hz in steps of 0.1~Hz, $A=0.1$ and 0.3~m/s$^2$; 30 of them strain-admissible), we recomputed $\Delta K_2$ in two counterfactuals, holding the recorded pre-impact state fixed. Removing the inertia modulation replaces $M_2(x,\varphi)$ by $M_2(x,0)$, which removes all dependence on $\varphi$ in Eq.~\eqref{eq:M2full}. Removing the receiver's phase sets $w^-=0$. Each counterfactual changes the sum of $\Delta K_2$ over the averaging window, and Fig.~\ref{fig:mech}(b) reports $|\sum\Delta K_2^{\rm cf}-\sum\Delta K_2|/|\sum\Delta K_2|$. The recomputed actual values agree with the energies recorded by the simulator to $1.5\times10^{-14}$.

\begin{figure}[!htbp]
\includegraphics[width=0.9\textwidth]{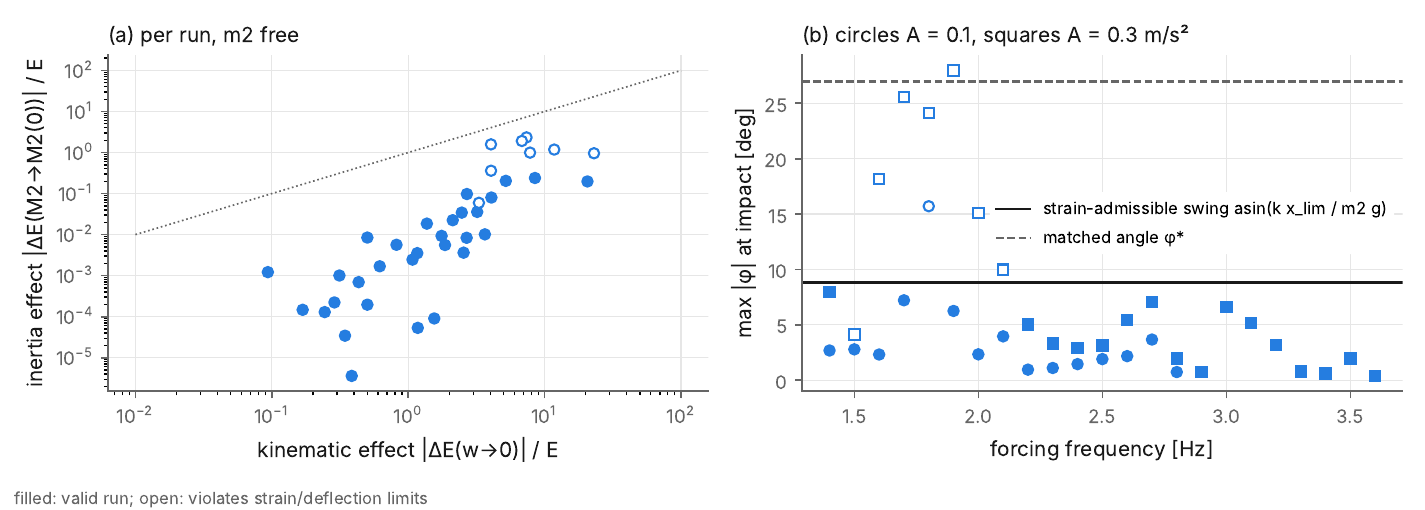}
\caption{(a) Inertia effect against phase effect for each run (filled: strain-admissible); dotted line: equality. (b) Largest pendulum swing at impact against frequency, with the quasi-static strain estimate and the mass-matching angle.}
\label{fig:gating}
\end{figure}

These are instantaneous attributions, not dynamical interventions: the trajectories are not re-simulated, and a receiver without inertia modulation would follow a different trajectory. They show which factor dominates the energy delivered by the impacts that actually occur. Over the strain-admissible runs, the inertia counterfactual changes the delivered energy by a median 0.46\% (maximum 24\%), and the phase counterfactual by a median 127\% (maximum $2\times10^3$\%). The largest swing at impact is $8.0^\circ$ (median $2.7^\circ$); the matched angle $27^\circ$ is reached only in strain-invalid runs (Fig.~\ref{fig:gating}). Under the same strain limit the free variant does not outperform the others (Table~\ref{tab:strain}): the pendulum changes the modal structure (Table~\ref{tab:modes}) and lowers the operating frequency, but it neither modulates the inertia appreciably nor raises the strain-feasible power.

\begin{table}[!htbp]
\caption{Best strain-feasible performance of the three variants: largest power in a strain-valid simulation (frequency, impacts per period), and the frequency range with at least 10~$\mu$W in strain-valid simulations (\code{s11\_numerical\_checks.py}, part \code{strain}).}
\label{tab:strain}
\begin{ruledtabular}
\begin{tabular}{lcccc}
Variant & best, $A=0.1$ m/s$^2$ & range $\ge10~\mu$W & best, $A=0.3$ m/s$^2$ & range $\ge10~\mu$W \\
\hline
$m_2$ free & 83 $\mu$W at 1.75 Hz (3) & 0.40 Hz & 57 $\mu$W at 2.15 Hz (2) & 1.30 Hz \\
$m_2$ frozen & 119 $\mu$W at 2.15 Hz (1) & 0.55 Hz & 91 $\mu$W at 2.40 Hz (1.4) & 1.40 Hz \\
$m_2$ removed & 23 $\mu$W at 3.20 Hz (1) & 0.30 Hz & 212 $\mu$W at 3.30 Hz (1) & 1.20 Hz \\
\end{tabular}
\end{ruledtabular}
\end{table}

\section{Reproducibility}
\label{sec:repro}

Code and data are in the public repository SlingshotX~\cite{code}, released under the MIT license. \code{SlingshotX-1.0} holds the Python package \code{slingshot}, its tests, the study scripts with their saved outputs (including unsuccessful and rejected cases), and the scripts that regenerate the figures of the Letter. The package requires NumPy, SciPy and Matplotlib (with a LaTeX installation for the figures; Fig.~1 is a TikZ/pgfplots source); the results were obtained with Python 3.13, NumPy 2.5, SciPy 1.18 and Matplotlib 3.11 on two CPU cores. Solver tolerances are given in Sec.~\ref{sec:numerics}. Paths below are relative to \code{SlingshotX-1.0}.

\begin{ruledtabular}
\begin{tabular}{p{0.36\linewidth}p{0.56\linewidth}}
\code{src/slingshot/params.py} & components, derived quantities, dimensionless groups, baseline design \\
\code{src/slingshot/model.py} & equations of motion, energy ledger, impact law, friction \\
\code{src/slingshot/simulate.py} & event-driven integrator (impacts, persistent contact, chattering) \\
\code{src/slingshot/linear.py} & linearization, periodic orbits, impulse branches, energy, resonances \\
\code{src/slingshot/compliant.py} & Hertzian contact law and its integrator \\
\code{src/slingshot/fe.py} & finite-element receiver \\
\code{tests/} & the verification tests of Table~\ref{tab:tests} \\
\code{studies/s1}--\code{s12} & the studies of Table~\ref{tab:map} \\
\code{studies/out/} & saved outputs of every study (JSON data, PDF and PNG figures) \\
\code{figures/make\_figures.py}, \code{figures/fig1\_device.tex} & Figs.~1--3 of the Letter and Figs.~S4--S5, from the saved outputs \\
\end{tabular}
\end{ruledtabular}

\smallskip
To reproduce the results, run \code{pip install -e ".[dev]"}, \code{pytest} and \code{python studies/<name>.py} in \code{SlingshotX-1.0} (3--25~min per study on two cores; fixed seeds 20261212 for the designs, 7 and 11 for the initial states).

\FloatBarrier

\end{document}